\documentclass[%
 reprint,
 amsmath,amssymb,
 aps,
floatfix,
]{revtex4-2}

\usepackage{graphicx}% Include figure files
\usepackage{dcolumn}% Align table columns on decimal point
\usepackage{bm}% bold math
\usepackage{hyperref}% add hypertext capabilities
\usepackage{textcomp}%
\usepackage{amsmath}

\renewcommand{\eqref}[1]{%
  \hyperref[#1]{Eq.~(\ref*{#1})}%
}

\newcommand{\fref}[2][]{%
  \hyperref[#2]{Fig.~\ref*{#2}#1}%
}
\begin{document}

\preprint{APS/123-QED}

\title{Robustness of pinwheel stabilization by long-range interactions}% Force line breaks with \\

\author{Fred Wolf\textsuperscript{1,2,3,4}}%
\author{Kerstin E. Schmidt\textsuperscript{1,5}}%
\author{Wolfgang Keil\textsuperscript{1,6,7}}
 \email{fred.wolf@ds.mpg.de, wolfgang.keil@curie.fr}
\affiliation{%
\textsuperscript{1}\small{G{\"o}ttingen Campus Institute for Dynamics of Biological Networks, University of G{\"o}ttingen, G{\"o}ttingen, Germany} \\
\textsuperscript{2}\small{Max Planck Institute for Dynamics and Self-Organization, G{\"o}ttingen, Germany} \\
\textsuperscript{3}\small{Bernstein Center for Computational Neuroscience, G{\"o}ttingen, Germany} \\
\textsuperscript{4}\small{Max Planck Institute for Multidisciplinary Sciences, G{\"o}ttingen, Germany} \\
\textsuperscript{5}\small{Neurobiology of Vision Lab,Brain Institute, Federal University of Rio Grande do Norte, Natal, Brazil} \\
\textsuperscript{6}\small{Institut Pierre-Gilles de Gennes, Paris, France} \\
\textsuperscript{7}\small{Max Planck Institute for Multidisciplinary Sciences, G{\"o}ttingen, Germany} \\
}%

%\noindent \textbf{\textsc{Mohammadreza Soltanipour\textsuperscript{1,2}, Aaron Nagel\textsuperscript{1-3}, Katrin I. Willig\textsuperscript{4} \& Fred Wolf\textsuperscript{1,2,5,6}}} \\


%\affiliation{
%\affiliation{
 %Third institution, the second for Charlie Author
%\affiliation{%



\begin{abstract}
Neurons in the mammalian primary visual cortex (V1) are often preferentially driven by only one of the two eyes and respond best to oriented bar stimuli at a particular position in the visual field. Most carnivorans and primates exhibit ordered columns of eye preference referred to as ocular dominance maps (ODMs). Similarly, orientation preferences in the V1 of these species are arranged into smooth and roughly periodic orientation preference maps (OPMs). Glires (rodents and lagomorphs), although in part clearly visual animals, apparently lack any orderly arrangement of preferred orientations. It is still controversial whether and how these dichotomic V1 functional architectures can be explained by the self-organized activity-dependent development of neuronal circuits and to what degree their development is influenced or dominated by biological constraints. We investigate how simple optimization dynamics and biological constraints can be used to understand quantitative features of the V1 circuits in carnivorans and primates on the one side and Glires on the other. We consider optimization models for the coordinated development of OPMs and the system of long-range tangential connections in V1. We show that, independent of the precise structure of the long-range coupling, the spatial organization of predicted OPMs is in good agreement with experiments, provided that the coupling exceeds a critical strength and range. Consequently, according to these theories, only experimental or genetic perturbations that substantially weaken tangential interactions or restrict their range may alter the spatially complex layout of OPMs.  
\end{abstract}

\maketitle

%\tableofcontents

\section{Introduction}

The interplay between the emergence of cortical maps and the emergence and refinement of clustered long-range horizontal connections has been a matter of long-standing debate \cite{Weliky:1994vx}, \cite{Ruthazer:1996p8152}, \cite{White:2001p6452}. In cats horizontal connections are unclustered during the first postnatal week prior to eye-opening. Around the time of eye-opening, crude clusters start emerging which are progressively refined and elaborated over the following weeks \cite{catz_90}, \cite{Lubke:1992tn}, \cite{Lubke:1992vn}. This refinement of horizontal connections has been shown to be influenced by alteration of activity patterns during this period \cite{Callaway:1991vk}, \cite{Lowel:1992tm}. Similarly, in ferrets the system of orientation-specific patches begins to develop around postnatal day 34 (P34), that is very shortly after eye-opening \cite{Durack:1996p8159}, and refines in subsequent weeks. In both cats and ferrets, postnatal cortical maturation, which is characterized by the rapid construction of neural circuits in supragranular layers of V1 and the refinement of clustered connections, occurs synchronously with the maturation of orientation-selective responses and the emergence of orientation preference maps (OPMs) \cite{Chapman:1993p8157}, \cite{Weliky:1994vx}, \cite{Chapman:1996p8158}, \cite{Godecke:1997to}, \cite{Chapman:1999tq}, \cite{White:2001p6452}, \cite{White:2007p220}. 

Is it a mere coincidence that these two features emergence in parallel during normal postnatal development? Or do long-range connections and OPMs mutually influence each other during their emergence and refinement? Can the simultaneous development of tangential connections and orientation maps be viewed as a dynamical optimization process? In this chapter, we shed light on these issues by studying optimization models for the coordinated development of long-range tangential connections and orientation maps. Previously, Wolf demonstrated the existence of a class of simple order parameter models in which orientation column patterns converge toward realistic non-crystalline, spatially quasi-periodic arrangements. Pinwheel rich configurations in this model class are stabilized by suppressive long-range interactions \cite{Wolf:2005p190}. Wolf and Kaschube et al. showed that the order parameter model analyzed by Wolf represents a one-parametric limit of a model for the simultaneous development of tangential connections and orientation preference patterns \cite{Kaschube:2010p6548}, \cite{Kaschube:2010vj}. In this chapter, we generalize these theoretical results by studying models with different types of biologically plausible long-range interactions and investigate how these interactions might mediate the stabilization of pinwheels in aperiodic irregular arrays. Two main causes may lead to a coordination of column development at widely separated sites in V1: (i) interactions mediated by the above-mentioned long-range horizontal connections \cite{Bosking:1997p5557}, \cite{Chisum:2003p5913}] or (ii) long-range correlations of visual input due to the statistics of natural scenes \cite{Field:1987p6269}, \cite{Ruderman:1994p4887}, \cite{Simoncelli:2001p6282}, \cite{Simoncelli:2003p4888}. These two interaction types may exhibit different spatial dependencies and respond differently to experimental manipulations. To assess whether long-range interactions of different kinds can, in principle, mediate pinwheel stabilization, we construct a variety of analytically solvable model instances in which long-range interactions spatially decay either exponentially or with power-law dependence. we present complete phase diagrams of stable solutions near the pattern formation threshold for these models. In addition, extensive numerical simulations of the different models are carried out to assess potential differences in their dynamics during the emergence of orientation selectivity as well as in the reorganizations taking place during later stages.

\section{Results}

\subsection*{The development of orientation preference maps and long-range connections as dynamical optimization process}

\begin{figure*}[t]
\includegraphics[width=\textwidth]{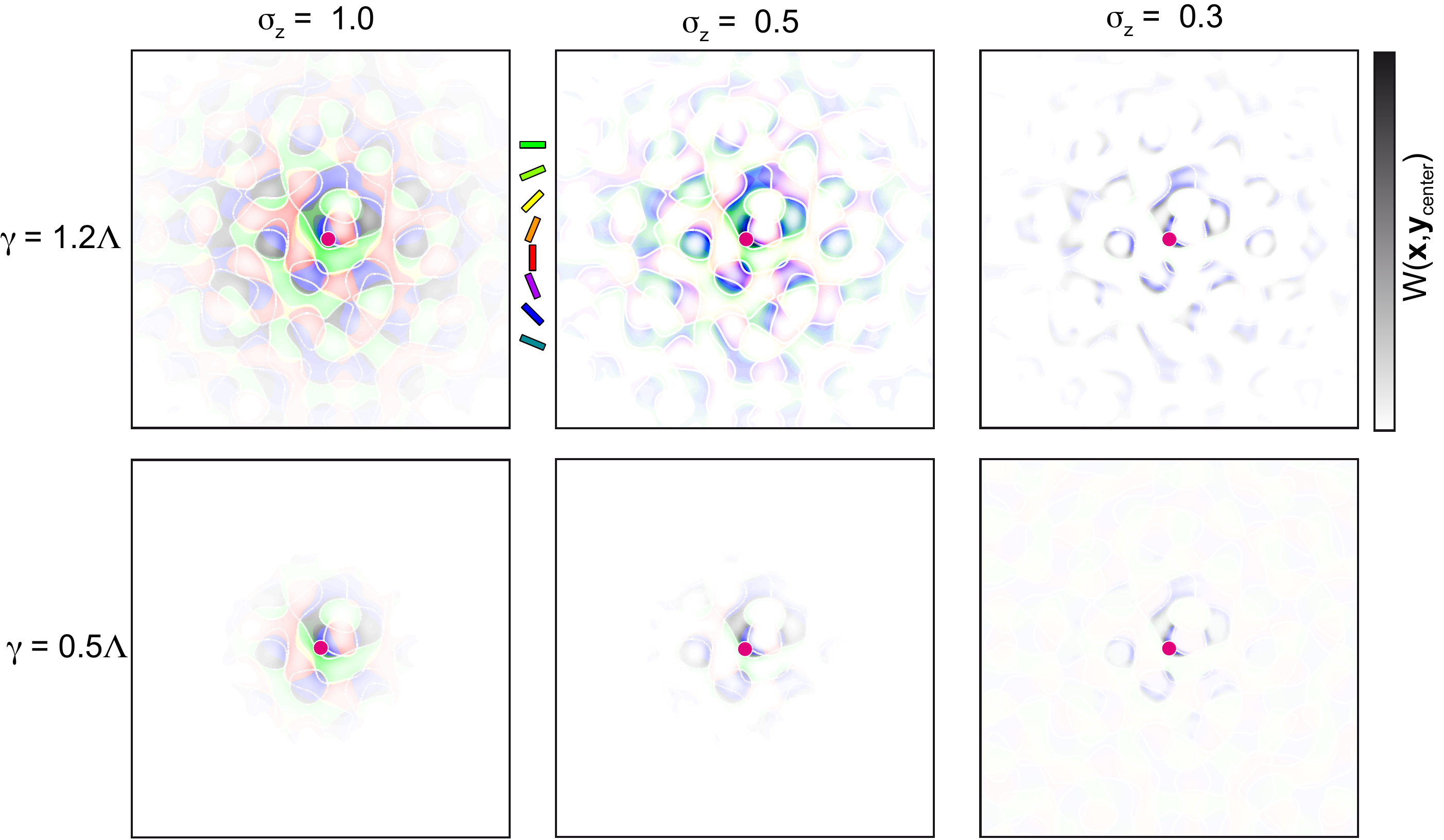}
\caption{Orientation-selective long-range connectivity as implemented by the function $W(\mathbf{x},\mathbf{y}_{center})$ (\eqref{eq1.6}) with exponentially decaying kernel $K(\mathbf{x})\sim\exp(-|\mathbf{x}|/\gamma)$ for different spatial ranges of interaction $\gamma$  and orientation specificities of the lateral connections $\sigma_{z}$. The red spot in the center is at $\mathbf{y}_{center}$ with orientation preference of $135^{\circ}$ (blue color). Brightness encodes absolute value of $W(\mathbf{x},\mathbf{y}_{center})$. For $\sigma_{z}=1$ connections are nearly unspecific with respect to the difference in preferred orientation. For $\sigma_{z}=0.3$ they almost exclusively connect domains with similar orientation preference around $135^{\circ}$. }
\label{Orientation-Selective-Long-Range-connection}
\end{figure*}

The pattern of long-range tangential connections can be described by a positive-definite function $W(\mathbf{x},\mathbf{y})$. Here, $\mathbf{x}$ and $\mathbf{y}$ represent the positions of two columns within the cortex and $W(\mathbf{x},\mathbf{y})$ gives the strength of connection between the neurons at $\mathbf{x}$ and $\mathbf{y}$. As a function of $\mathbf{x}$, $W(\mathbf{x},\mathbf{y})$ describes the area of projection of the neurons at location y. As a function of $\mathbf{y}$, $W(\mathbf{x},\mathbf{y})$ describes areas of the regions of the visual cortex from which the neurons at location $\mathbf{x}$ receive synaptic inputs. We will assume in the following that the coupling between the sites $\mathbf{x}$ and $\mathbf{y}$ is symmetric, i.e. $W(\mathbf{x},\mathbf{y})=W(\mathbf{y},\mathbf{x})$. Three phenomenological requirements are made in order to define a suitable variational dynamics: (1) Both the system of tangential connections and the system of orientation preference columns converge to a stationary state during development. (2) The development of orientation preferences at distant locations within the cortex is coupled via long-range interactions. (3) In the absence of these long-range interactions, the orientation preference pattern should converge to a stable stripe pattern. The first requirement should ensure that the model reproduces the experimentally observed structure of tangential connections. The second requirement ensures causality. The last requirement implies that the model reproduces the behavior of models that have local interactions only.
We start by proposing an energy functional F[z,W] from which the dynamics for the coupled dynamics of the connections $W(\mathbf{x},\mathbf{y})$ and the orientation preference pattern $z(\mathbf{x})$ can be derived via gradient descent
\begin{equation}
    \partial_{t}z(\mathbf{x})	=	-\frac{\delta F[z,W]}{\delta\bar{z}(\mathbf{x})}
\label{eq1.1}
\end{equation}
\begin{equation}
    \partial_{t}W(\mathbf{x})	=	-\frac{\delta F[z,W]}{\delta W(\mathbf{x},\mathbf{y})}\,.
\label{eq1.2}
\end{equation}
As an energy functional to be minimized, we propose
\begin{widetext}
\begin{equation}
\begin{split}
    \mathcal{F}[z,W]	&=	-\int d^{2}\mathbf{p}\,r|z(\mathbf{p})|^{2}+\int d^{2}\mathbf{p}\,\left|\left(\Delta+k_{c}^{2}\right)z(\mathbf{p})\right|^{2}-\frac{1}{2}g_{sr}\int d^{2}\mathbf{p}\,|z(\mathbf{p})|^{4}\\
		&+\frac{1}{2\tau}\iint d^{2}\mathbf{p}\,d^{2}\mathbf{q}\,W^{2}(\mathbf{p},\mathbf{q})-h_{lr}\frac{\sigma_{z}^{2}}{\tau}\iint d^{2}p\,d^{2}q\,W(\mathbf{p},\mathbf{q})\mathcal{K}(\mathbf{p},\mathbf{q})e^{-|z(\mathbf{p})-z(\mathbf{q})|^{2}/2\sigma_{z}^{2}}\,,
\label{eq1.3}
\end{split}
\end{equation}
\end{widetext}
with positive and symmetric kernel $\mathcal{K}(\mathbf{p},\mathbf{q})=\mathcal{K}(\mathbf{q},\mathbf{p})$, and a time constant $\tau$ . 
From \eqref{eq1.1}, \eqref{eq1.2} the coupled dynamics of $W(\mathbf{x},\mathbf{y})$ and $z(\mathbf{x})$ is obtained:

\begin{widetext}
\begin{equation}
\begin{split}
    \partial_{t}z(\mathbf{x})&=L_{SH}[z]+g_{sr}z(\mathbf{x})|z(\mathbf{x})|^{2} \\
    &+\frac{h_{lr}}{\tau}\int d^{2}y\left[z(\mathbf{y})-z(\mathbf{x})\right]\mathcal{K}(\mathbf{x},\mathbf{y})W(\mathbf{x},\mathbf{y})e^{-|z(\mathbf{x})-z(\mathbf{y})|^{2}/2\sigma_{z}^{2}}
\label{eq1.4}
\end{split}
\end{equation}
\begin{equation}
    \tau\partial_{t}W(\mathbf{x},\mathbf{y})=-W(\mathbf{x},\mathbf{y})+h_{lr}\,\sigma_{z}^{2}\mathcal{K}(\mathbf{x},\mathbf{y})e^{-|z(\mathbf{x})-z(\mathbf{y})|^{2}/2\sigma_{z}^{2}}\,,
\label{eq1.5}
\end{equation}
\end{widetext}
with $L_{SH}$ being the Swift-Hohenberg operator $L_{SH}=r-(\Delta+k_{c}^{2})^{2}$. It follows that the parameter $h_{lr}$ is a coupling constant which describes the strength and sign of the interaction given by $W(\mathbf{x},\mathbf{y})$. If $h_{lr} = 0$, the orientation preference pattern develops freely according to a standard Swift-Hohenberg equation \cite{Cross:1993p922}, \cite{Cross:2009vp}. For $r>0$ the homogeneous state $z(\mathbf{x})=0$ is unstable with respect to a finite band of Fourier modes. After the emergence of an orientation preference pattern with numerous pinwheels, convergence toward stripe patterns via pinwheel annihilation is the expected model behavior. The system of long-range connections relaxes toward $W(\mathbf{x},\mathbf{y})=0$, i.e. no tangential connections, with time constant $\tau$ . If $h_{lr}\neq0$ in \eqref{eq1.4}, \eqref{eq1.5}, $W(\mathbf{x},\mathbf{y})$ and $z(\mathbf{x})$ mutually influence each other during development. It will now be investigated whether this mutual influence is able to stabilize the pinwheel-rich layouts, reproducing the experimentally observed common design of orientation preference maps in V1 \cite{Kaschube:2010p6548}. In order to do so, we introduce the simplifying assumption that the tangential connections change much faster than the pattern of preferred orientations. In this case, while the connections attain equilibrium, the pattern of orientation preferences changes only slightly. The variable $W(\mathbf{x},\mathbf{y})$ can then be adiabatically eliminated from the system of equations. From experimental data, this adiabatic elimination can be justified by the fact that the tangential connections appear to link columns with similar orientation preferences early in the development of selective columns \cite{catz_90}. Such early selectivity would not be expected if the orientation preference pattern changed faster than $W(\mathbf{x},\mathbf{y})$. The pattern of connections in the stationary state reads 

\begin{equation}
    W(\mathbf{x},\mathbf{y})=\mathcal{K}(\mathbf{x},\mathbf{y})e^{-|z(\mathbf{x})-z(\mathbf{y})|^{2}/2\sigma_{z}^{2}}\,.
\label{eq1.6}
\end{equation}

In the following, I assume translational and rotational invariance of $\mathcal{K}(\mathbf{x},\mathbf{y})$, i.e. $\mathcal{K}(\mathbf{x},\mathbf{y})=\mathcal{K}(\mathbf{x}-\mathbf{y})$. For spatially decaying interaction kernel $\mathcal{K}(|\mathbf{x|})$, \eqref{eq1.6} realizes the experimental observation that the mature pattern of the long-range tangential connections selectively connects orientation columns with similar orientation preferences if within a certain distance \cite{Bosking:1997p5557}, \cite{Schmidt:1997p6453}, \cite{Chisum:2003p5913}. With the assumption of rotational symmetry effects of axial selectivity \cite{Bosking:1997p5557}, \cite{Schmidt:1997p6453} are neglected. The system of long-range tangential connections given by \eqref{eq1.6} links an orientation column at a location $\mathbf{y}$ with the orientation columns in the area determined by the function $\mathcal{K}(\mathbf{x},\mathbf{y})$ that have a similar preferred orientation as the position $\mathbf{y}$. The parameter $\sigma_{z}$ determines the selectivity of the connections in \eqref{eq1.6}. The smaller $\sigma_{z}$ is, the more orientation-selective they are. The choice of the kernel $\mathcal{K}(\mathbf{x})$ will play the key role in the present chapter. As the model is rather general, the spatial dependency of the lateral interactions is not easily inferred from experiment. The main goal of the following analysis is therefore to investigate the influence of different choices of $\mathcal{K}(\mathbf{x})$ on the dynamics of the model as well as its attractor states. Typical examples of $W(\mathbf{x},\mathbf{y})$ with an exponential kernel $\mathcal{K}(|\mathbf{x}|)=1/(2\pi\gamma^{2})e^{-|\mathbf{x}|/\gamma}$ are shown in \fref{Orientation-Selective-Long-Range-connection} for different spatial ranges $\gamma$  and connection specificities $\sigma_{z}$.

With the above “slaving” of $W(\mathbf{x},\mathbf{y})$ to the dynamics of $z(\mathbf{x})$, the coupled system of equations (\eqref{eq1.4}, \eqref{eq1.5}), reduces to an effective dynamics of $z(\mathbf{x})$, given by

\begin{equation}
\begin{split}
\partial_{t}z(\mathbf{x})&=L_{SH}z(\mathbf{x})+g_{sr}z(\mathbf{x})|z(\mathbf{x})|^{2}\\
    &+g_{lr}\int d^{2}y\left[z(\mathbf{y})-z(\mathbf{x})\right]K(|\mathbf{x}-\mathbf{y}|)e^{-|z(\mathbf{x})-z(\mathbf{y})|^{2}/\sigma_{z}^{2}}\,,
\label{eq1.7}
\end{split}
\end{equation}

with $g_{lr}=\frac{h_{lr}^{2}\sigma_{z}^{2}}{\tau}$ and $K(|\mathbf{x}-\mathbf{y}|)=\mathcal{K}^{2}(|\mathbf{x}-\mathbf{y}|)$. 
Note that the long-range interactions which enter in the effective equation for $z(\mathbf{x})$ involve the squared spatial dependence of $W(\boldsymbol{x},\boldsymbol{y})$. It is worth mentioning that this effective dynamics for the orientation preference map is again variational, and can be derived via 
\begin{equation}
    \partial_{t}z(\mathbf{x})=-\frac{\delta\mathcal{G}[z]}{\delta\bar{z}(\mathbf{x})}\,,
\label{eq1.8}
\end{equation}
from the energy functional 
\begin{widetext}
\begin{equation}
\begin{split}
\mathcal{G}[z]	&=	-\int d^{2}x\,\left(r|z(\mathbf{x})|^{2}+\left|\left(\Delta+k_{c}^{2}\right)z(\mathbf{x})\right|^{2}-\frac{1}{2}g_{sr}\int d^{2}\mathbf{x}\,|z(\mathbf{x})|^{4}\right)\\
		&-\frac{1}{2}g_{sr}\int d^{2}\mathbf{x}\,|z(\mathbf{x})|^{4}+\,g_{lr}\,\sigma_{z}^{2}\iint d^{2}\mathbf{w}\,d^{2}\mathbf{y}\,K(|\mathbf{w}-\mathbf{y}|)e^{-\frac{|z(\mathbf{w})-z(\mathbf{y})|^{2}}{\sigma_{z}^{2}}}\,.
\label{eq1.9}
\end{split}
\end{equation}
\end{widetext}

\subsection*{Weakly nonlinear analysis of the long-range interaction model}

\subsubsection*{Dynamics up to third-order terms in $z(\mathbf{x})$}

In the vicinity of the bifurcation point of the orientation preference pattern, the steady states of the model \eqref{eq1.7} are determined by the third-order $z(\mathbf{x})$-terms \cite{Cross:1993p922}, \cite{Cross:2009vp}. In order to determine these third-order terms, the right hand side of \eqref{eq1.7} has to be rewritten as a Volterra series with respect to $z(\mathbf{x})$, relative to the homogeneous state $z(\mathbf{x})=0$ by series expansion of the integrand of the interaction term in $(z(\mathbf{x}), z(\mathbf{y}))$. For small $z(\mathbf{x})$ or relatively weak orientation selectivity $\sigma_{z}\sim\mathcal{O}(z)$ of the tangential connections, \eqref{eq1.6} becomes

\begin{equation}
    W(\mathbf{x},\mathbf{y}|\,z)\approx g_{lr}K(\mathbf{x}-\mathbf{y})\left(1-\frac{|z(\mathbf{x})-z(\mathbf{y})|^{2}}{\sigma_{z}^{2}}\right)
\label{eq2.1}
\end{equation}

and consequently, the terms up to third order in $z(\mathbf{x})$ of \eqref{eq1.7} which originate from the non-local lateral interactions are given by 
\begin{widetext}
\begin{equation}
\begin{split}
    N_{nonlocal} &\approx g_{lr}\int d^{2}y[z(\mathbf{y})-z(\mathbf{x})]K(\mathbf{x}-\mathbf{y})\left(1-\frac{|z(\mathbf{x})-z(\mathbf{y})|^{2}}{\sigma_{z}^{2}}\right)\\
    &= g_{lr}L[z]+g_{lr}N_{3}[z,z,\bar{z}]\,.
\label{eq2.2}
\end{split}
\end{equation}
\end{widetext}

Thus, one obtains a non-local linear operator
\begin{equation}
    L[z]=-z(\mathbf{x})+\int d^{2}y\,K(\mathbf{x}-\mathbf{y})z(\mathbf{y})
\label{eq2.3}
\end{equation}

and a non-local cubic operator
\begin{widetext}
\begin{equation}
\begin{split}
    N_{3}[z,z,\bar{z}]	&=	\frac{1}{\sigma_{z}^{2}}|z(\mathbf{x})|^{2}z(\mathbf{x})+2\frac{z(\mathbf{x})}{\sigma_{z}^{2}}\int d^{2}yK(\mathbf{x}-\mathbf{y})|z(\mathbf{y})|^{2}\\
		&-2\frac{|z(\mathbf{x})|^{2}}{\sigma_{z}^{2}}\int d^{2}yK(\mathbf{x}-\mathbf{y})z(\mathbf{y})-\frac{z(\mathbf{x})^{2}}{\sigma_{z}^{2}}\int d^{2}yK(\mathbf{x}-\mathbf{y})\bar{z}(\mathbf{y})\\
		&-\frac{1}{\sigma_{z}^{2}}\int d^{2}yK(\mathbf{x}-\mathbf{y})z(\mathbf{y})|z(\mathbf{y})|^{2}+\frac{\bar{z}(\mathbf{x})}{\sigma_{z}^{2}}\int d^{2}yK(\mathbf{x}-\mathbf{y})z^{2}(\mathbf{y})\,.
\label{eq2.4}
\end{split}
\end{equation}
\end{widetext}

The linear term $L[z]$ has a spectrum of eigenvalues 
\begin{equation}
    \lambda(k)=-1+F_{0}(k)\,,
\label{eq2.5}
\end{equation}

where 

\begin{equation}
    F_{0}(k)=\int_{0}^{\infty}dr(rK(r))J_{0}(rk)
\label{eq2.6}
\end{equation}

is the Hankel transform of the kernel $K(r)$ ($J_{0}(x)$ is the zeroth-order Bessel-function of the first kind. The first term in Equation [eq:additional-linear-spectrum] is just a shift of the entire spectrum. The second term depends on k and thus changes the form of the spectrum. However, if the kernel $K(r)$ mediating intracortical interactions is sufficiently long-range, its Hankel transform $F_{0}(k)$ is a rapidly decaying function in $k$ and $F_{0}(k=k_{c})\approx0$. Thus, this term does not alter the linear growth rates for sufficiently long-range interactions. To describe the formation of a repetitive orientation map, the complete linear operator $L_{SH}[z]+g_{lr}L[z]$ must exhibit a single finite-wavelength maximum in its spectrum. Near pattern formation onset, the precise shape of the spectrum does not impact on the solutions and their stability \cite{Manneville:1990vo}, \cite{Cross:1993p922}. The third-order approximation of the model may thus be written as 

\begin{equation}
    \partial_{t}z(\mathbf{x})=L_{SH}[z]++g_{sr}N_{local}[z]+g_{lr}N_{3}[z,z,\bar{z}]\,.
\label{eq2.7}
\end{equation}

The above approximations result in partial integro-differential equation with non-local cubic nonlinearities which is valid in the vicinity of the bifurcation point. Approximate non-trivial fixed points of such dynamics as well as their stability can be determined via weakly nonlinear analysis by calculating the so-called angle-dependent interaction functions corresponding to the cubic nonlinearities. 

\subsubsection*{Mapping the long-range interaction model to a one-parametric model}

The nonlinearities in \eqref{eq2.7} consist of a local and a non-local part which depend on three parameters $g_{lr}$, $\sigma_{z}^{2}$, and $g_{sr}$ in addition to possible parameters of the interaction kernel $K(|\mathbf{x}|)$. To facilitate a complete characterization of the fixed point of this dynamics, a reduction of the number of parameters is desirable. In fact, as the following calculation shows, for sufficiently long-range kernel the number of parameters in addition to the kernel parameters can be effectively reduced to one.

The six terms of the cubic part (\eqref{eq2.4}) are given by 

\begin{align}
    N_{3}^{1}[z,z,\bar{z}]&=|z(\mathbf{x})|^{2}z(\mathbf{x})\frac{1}{\sigma_{z}^{2}}\\N_{3}^{2}[z,z,\bar{z}]&=2\frac{z(\mathbf{x})}{\sigma_{z}^{2}}\int d^{2}yK(\mathbf{x}-\mathbf{y})|z(\mathbf{y})|^{2}\\N_{3}^{3}[z,z,\bar{z}]&=-\frac{|z(\mathbf{x})|^{2}}{\sigma_{z}^{2}}\int d^{2}yK(\mathbf{x}-\mathbf{y})z(\mathbf{y})\\N_{3}^{4}[z,z,\bar{z}]&=-\frac{z(\mathbf{x})^{2}}{\sigma_{z}^{2}}\int d^{2}yK(\mathbf{x}-\mathbf{y})\bar{z}(\mathbf{y})\\N_{3}^{5}[z,z,\bar{z}]&=-\frac{1}{\sigma_{z}^{2}}\int d^{2}yK(\mathbf{x}-\mathbf{y})z(\mathbf{y})|z(\mathbf{y})|^{2}\\N_{3}^{6}[z,z,\bar{z}]&=+\frac{\bar{z}(\mathbf{x})}{\sigma_{z}^{2}}\int d^{2}yK(\mathbf{x}-\mathbf{y})z^{2}(\mathbf{y})\,.
\label{eq2.8}
\end{align}

According to Equations 

\begin{equation}
\begin{split}
    g(\alpha) &=-e^{-i\mathbf{k}_{0}\mathbf{x}}\left[N_{3}^{z}(e^{i\mathbf{k}_{0}\mathbf{x}},e^{i\mathbf{h}(\alpha)\mathbf{x}},e^{-i\mathbf{h}(\alpha)\mathbf{x}})\right.\\ 
    &+e^{-i\mathbf{k}_{0}\mathbf{x}}\left.N_{3}^{z}(e^{i\mathbf{h}(\alpha)\mathbf{x}},e^{-i\mathbf{h}(\alpha)\mathbf{x}},e^{i\mathbf{k}_{0}\mathbf{x}})\right]
\label{g function definition 1}
\end{split}
\end{equation}

\begin{equation}
    \begin{split}
        f(\alpha)&=-\frac{1}{2}e^{-i\mathbf{k}_{0}\mathbf{x}}\left[N_{3}^{z}(e^{i\mathbf{h}(\alpha)\mathbf{x}},e^{-i\mathbf{h}(\alpha)\mathbf{x}},e^{i\mathbf{k}_{0}\mathbf{x}})\right.\\
        &+e^{-i\mathbf{k}_{0}\mathbf{x}}\left.N_{3}^{z}(,e^{-i\mathbf{h}(\alpha)\mathbf{x}},e^{i\mathbf{h}(\alpha)\mathbf{x}},e^{i\mathbf{k}_{0}\mathbf{x}})\right]\,,
\label{f function definition 1}
    \end{split}
\end{equation}

the angle-dependent interaction functions corresponding to these operators are given by 
\begin{align}
    g_{1}(\alpha)&=-\frac{2}{\sigma_{z}^{2}}\\g_{2}(\alpha)&=-\frac{2}{\sigma_{z}^{2}}\left(1+F_{0}(k_{c}\sqrt{(2(1-\cos\alpha))})\right)\\g_{3}(\alpha)&=\frac{4}{\sigma_{z}^{2}}F_{0}(k_{c})\\g_{4}(\alpha)&=\frac{2}{\sigma_{z}^{2}}F_{0}(k_{c})\\g_{5}(\alpha)&=\frac{2}{\sigma_{z}^{2}}F_{0}(k_{c})\\g_{6}(\alpha)&=-\frac{2}{\sigma^{2}}\left(F_{0}(k_{c}\sqrt{(2(1+\cos\alpha))})\right)
\label{eq2.9}
\end{align}
and 
\begin{widetext}
\begin{align}
    f_{1}(\alpha)&=-\frac{1}{\sigma_{z}^{2}}\\f_{2}(\alpha)&=-\frac{1}{\sigma_{z}^{2}}\left(F_{0}(k_{c}\sqrt{(2(1+\cos\alpha))})+F_{0}(k_{c}\sqrt{(2(1-\cos\alpha))})\right)\\f_{3}(\alpha)&=\frac{2}{\sigma_{z}^{2}}F_{0}(k_{c})\\f_{4}(\alpha)&=\frac{1}{\sigma_{z}^{2}}F_{0}(k_{c})\\f_{5}(\alpha)&=\frac{1}{\sigma_{z}^{2}}F_{0}(k_{c})\\f_{6}(\alpha)&=-\frac{1}{\sigma_{z}^{2}}\,.
\label{eq2.10}
\end{align}
\end{widetext}

The complete angle-dependent g-function of \eqref{eq2.7} then reads
\begin{widetext}
\begin{equation}
    g(\alpha) = g_{2}\left(\frac{g_{1}}{g_{2}}+\left(F_{0}(k_{c}\sqrt{(2(1+\cos\alpha))})+F_{0}(k_{c}\sqrt{(2(1-\cos\alpha))})\right)\right)\,,
\label{eq2.11}
\end{equation}
\end{widetext}

with effective coefficients (see also \cite{Kaschube:2010vj})

\begin{align}
    g_{2}&=-2\hat{g}_{lr}\\g_{1}&=-2g_{sr}-4\hat{g}_{lr}\left(1-2F_{0}(k_{c})\right)\,.
\label{eq2.12}
\end{align}

and $\hat{g}_{lr}=g_{lr}/\sigma_{z}^{2}$. Only the shape and not the absolute value of $g(\alpha)$ is relevant to pattern selection, i.e. the determination of stable solutions near threshold \cite{Manneville:1990vo}, \cite{Cross:1993p922}, \cite{Wolf:2005ug}, \cite{Cross:2009vp}. The shape of $g(\alpha)$ only depends on the ratio of $g_{1}$ and $g_{2}$. Furthermore, one of the effective coefficients $g_{1}$,$\,g_{2}$ can always be absorbed by a rescaling of the field $z(\mathbf{x})$. One can thus, without loss of generality, reparametrize the model by introducing a single effective coupling parameter g, i.e. $2-g=g_{2}$ and $g=g_{1}$, such that

\begin{widetext}
\begin{align}
    g(\alpha)&\approx g+(2-g)\left(F_{0}(k_{c}\sqrt{(2(1+\cos\alpha))})+F_{0}(k_{c}\sqrt{(2(1-\cos\alpha))})\right)\\f(\alpha)&=g(\alpha)/2\,,
\label{eq2.13}
\end{align}
\end{widetext}

with $0\leq g\leq2$. If the spatial kernel K(r) mediating intracortical interactions is sufficiently long-range, its Hankel transform $F_{0}(k)$ is a rapidly decaying function in k, and $F_{0}(k=k_{c})\approx0$. Hence, with the above choice of parametrization, the parameter $g$ is the minimal value of the angle-dependent interaction function for large interaction ranges. The above results establish that the complete set of attractor states of the long-range interaction model (\eqref{eq1.7}) is approximately determined by a single parameter in addition to the parameters of the interaction kernel $K(r)$. From $2-g=-2\hat{g}_{lr}$, it is obvious that long-range interactions in the model are always suppressive, as $\hat{g}_{lr}$ has to be smaller than zero. The smaller the effective parameter $g$, the more strongly suppressive are the long-range interactions. The equation $g_{sr}=\frac{3}{2}(\frac{4}{3}-g)-2(2-g)F_{0}(k_{c})$, implies that for large interaction ranges, i.e. $F_{0}(k_{c})\approx0$, the coefficient of the local term $g_{sr}$ becomes positive if $g<4/3$. Hence, for $g<4/3$ and large interaction ranges, the dynamics is exclusively stabilized by the non-local interactions. 

In the following, we analyze specific models with biologically plausible interaction kernels of different spatial dependence. The main question is, whether and how different types of long-range interaction are able to stabilize pinwheel-rich aperiodic OPM layouts. This question is answered in analytical calculations as well as numerical simulations. In the remainder of this chapter, phase diagrams are obtained analytically for the one-parametric limit corresponding to each of the specific models. Weakly nonlinear analysis is always used to determine the essentially complex planform (ECP) fixed points of such dynamics as well as their stability properties via the angle-dependent interaction functions. Numerical results, however, are obtained by simulating all of the cubic nonlinearities (\eqref{eq2.4}) in the effective dynamics of $z(\mathbf{x})$ (\eqref{eq2.7}).

\subsection*{Numerical procedures}

The methods used to numerically solve \eqref{eq2.7} were adapted from \cite{Heide:2005uk}, \cite{Reichl:2009p7339} and are only briefly summarized in the following. A fully implicit integrator was used to avoid numerical instabilities and to enable the use of increasing step sizes when approaching an attractor state. The equation 
\begin{equation}
\begin{split}
\partial_{t}\,z(\mathbf{x},t)&=L_{SH}z(\mathbf{x},t)+N[z(\mathbf{x},t)]\,\\ L_{SH}&=r-\left(k_{c}^{2}+\Delta\right)^{2}\,
\end{split}
\end{equation}

was discretized in time using a Crank-Nicolson scheme: 
\begin{equation}
    \frac{z_{t+1}-z_{t}}{\Delta t}=\frac{\left(L_{SH}z_{t+1}+N[z_{t+1}]\right)+\left(L_{SH}z_{t}+N[z_{t}]\right)}{2}\,.
\end{equation}

This nonlinear difference equation was iteratively solved for $z_{t+1}$ by finding the root of the function 
\begin{widetext}
\begin{equation}
    G[z_{t+1}]=\left(-L_{SH}+\frac{2}{\Delta t}\right)z_{t+1}-N[z_{t+1}]-\left(\left(L_{SH}+\frac{2}{\Delta t}\right)z_{t}+N[z_{t}]\right)
\end{equation}
\end{widetext}

with Newton's method. 2-dimensional space was discretized with $N\times N$ grid points leading to an $N\times N$ dimensional state vector $\mathbf{u}$. The Newton iteration at step k is then given by 

\begin{equation}
    DG(u^{k})\Delta\mathbf{u}^{k}=-G(\mathbf{u}^{k}),\quad\mathbf{u}^{k+1}=\mathbf{u}^{k}+\Delta\mathbf{u}^{k}\,,
\label{eq3}
\end{equation}

with $DG$ being the Jacobian of $G$. With $A=DG(\mathbf{u}^{k})$, $\mathbf{b}=-G(\mathbf{u}^{k})$, \eqref{eq3} is a linear equation of the form $A\mathbf{x}=\mathbf{b}$. $DG$ was not explicitly computed and instead the action of $DG$ on $\Delta\mathbf{u}^{k}$ was approximated using finite differences (matrix-free method). To solve the linear system \eqref{eq3}, a Generalized Minimum Residual (GMRES) algorithm \cite{Saad:1986wi} combined with a preconditioner to improve convergence was used. A preconditioner $M$ is multiplied to $A\mathbf{x}=\mathbf{b}$ such that $M^{-1}A$ is close to unity. A preconditioner suitable for the Swift-Hohenberg model is the inverse of the Swift-Hohenberg operator in Fourier space with a small shift $0<\epsilon\ll1$ in order to avoid singularities, i.e. 

\begin{equation}
    M=\left(\epsilon+\left(k^{2}-k_{c}^{2}\right)^{2}+\frac{2}{\Delta t}\right)^{-1}\,.
\end{equation}

In the integration scheme, a line search method was used to ensure global convergence of Newton's method. \eqref{eq3} is thus modified to $\mathbf{u}^{k+1}=\mathbf{u}^{k}+\lambda\Delta\mathbf{u}^{k}\,$, where the function $f(\mathbf{u}^{k})=\frac{1}{2}G(\mathbf{u}^{k})G(\mathbf{u}^{k})$ is iteratively minimized with respect to $\lambda$ . To increase speed, in particular when the dynamics approached attractor states, an adaptive step size control was implemented as described in \cite{Press:248957}. The above integration scheme was implemented in C++ using the \textit{PetSc} library.

\subsection*{Specific models and their phase diagrams}

\subsubsection*{Gaussian interactions}

\begin{figure*}[t]
\includegraphics[width=\textwidth]{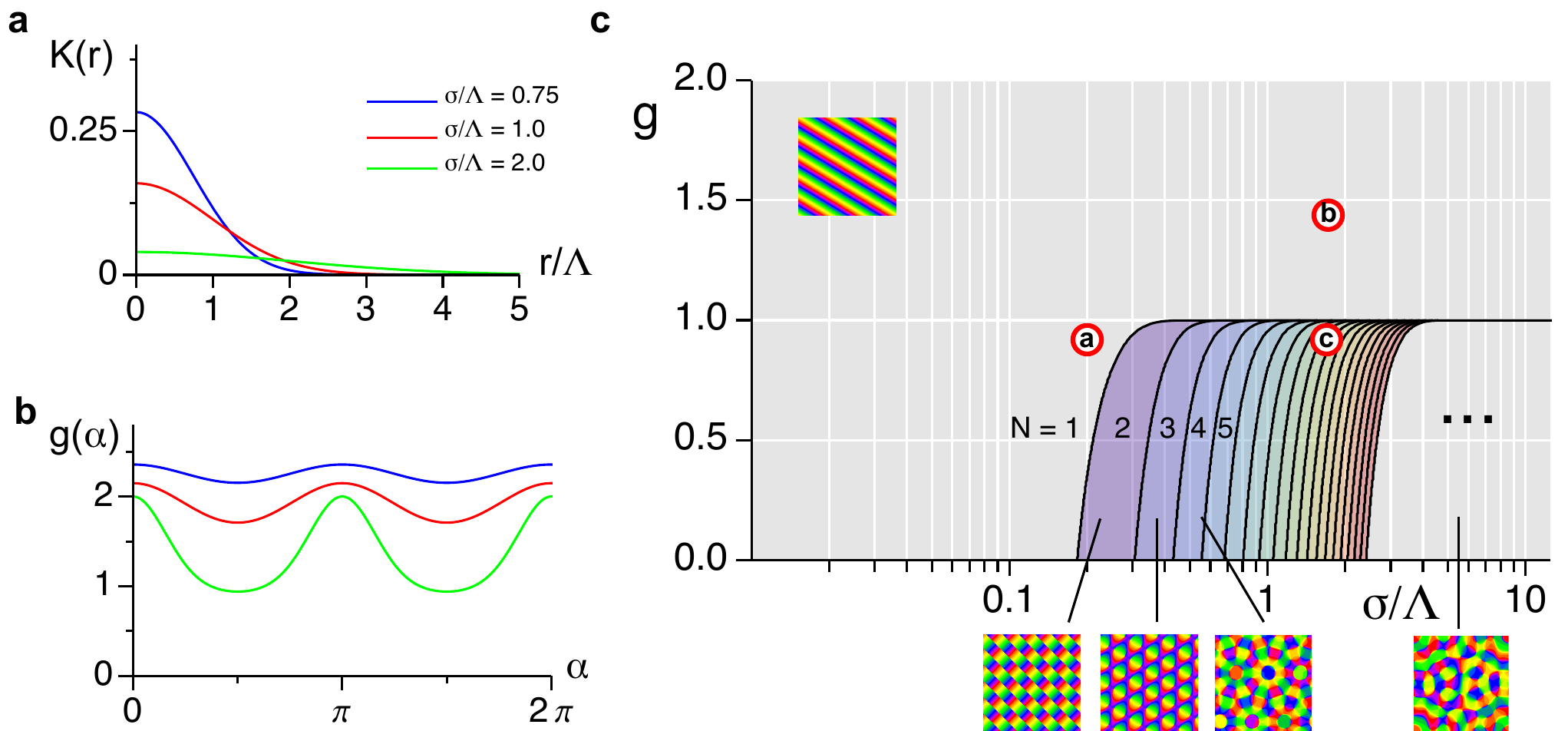}
\caption{Phase diagram of the one-parametric limit of the long-range interaction model with interactions decaying as $K(r)=e^{-r^{2}/2\sigma^{2}}$. (a) Gaussian interaction kernels for different width of the intracortical interaction $\sigma/\Lambda=0.75$ (blue line), $\sigma/\Lambda=1.0$ (red line), and $\sigma/\Lambda=2.0$ (green line). (b) Angle-dependent interaction functions for different interaction ranges (colors as in a) and g=0.9. (c) Phase diagram of the model. The graph shows the regions in the g-$\sigma/\Lambda$ -plane in which n-ECPs have minimal energy (n=1-20, n>20 dots). The letters a-c in the phase diagram mark the values of g and $\sigma/\Lambda$  that correspond to the parameters $g_{sr},\,g_{lr}$, and $\sigma/\Lambda$  at which the numerical solutions in \fref{Dynamics-Gaussian-Model} for the complete third-order approximation of the long-range interaction model (\eqref{eq2.7}) were obtained. }
\label{Phase-Diagram-Gauss}
\end{figure*}

Wolf as well as Kaschube et al. \cite{Wolf:2005p190}, \cite{Kaschube:2010p6548}] assumed the long-range interaction to decay as a Gaussian\ref{Phase-Diagram-Gauss}, i.e.
\begin{equation}
    K(r)=\frac{e^{-r^{2}/2\sigma^{2}}}{2\pi\sigma^{2}}
\end{equation}

The Hankel transform $F_{0}(k)$ of this kernel is $F_{0}(k)=e^{-k^{2}\sigma^{2}/2}$ and, hence, the angle-dependent interaction function of this model according to \eqref{g function definition 1} is given by

\begin{equation}
    g(\alpha)	=	g+(2-g)2e^{-k_{c}^{2}\sigma^{2}}\cosh(k_{c}^{2}\sigma^{2}\cos\alpha)\,.
\end{equation}

The one-parametric limit of the long-range interaction model with Gaussian interactions corresponds to the Wolf model \cite{Wolf:2005p190}. The angle-dependent interaction function $g(\alpha)$ is depicted in \fref[b]{Phase-Diagram-Gauss} for different interaction ranges. The function is parametrized by only two variables, namely the coupling parameter g and the interaction range compared to the size of the typical column spacing $\sigma/\Lambda$ . According to weakly nonlinear analysis, pattern selection in this model can thus be summarized in a two-dimensional phase diagram which depicts the regions in the $g-\sigma/\Lambda$ -Plane in which $n$-ECPs have minimal energy. In doing so, one exactly recovers the phase diagram obtained in \cite{Wolf:2005p190} (\fref[c]{Phase-Diagram-Gauss}). Whereas for $g>1$ and for short-range interactions pinwheel-free stripe patterns exhibit minimal energy, they lose stability for g<1 and sufficiently large $\sigma$. In this regime, $n$-ECPs with several active modes exhibit minimal energy. Solutions with the same number of active modes are energetically degenerate due to permutation symmetry \cite{Wolf:2005p190}. For large $n$, $n$-ECP solutions quantitatively resemble the experimentally observed common design of orientation preference maps.

\begin{figure*}[t]
\includegraphics[width=0.95\textwidth,height=0.8\textheight,keepaspectratio]{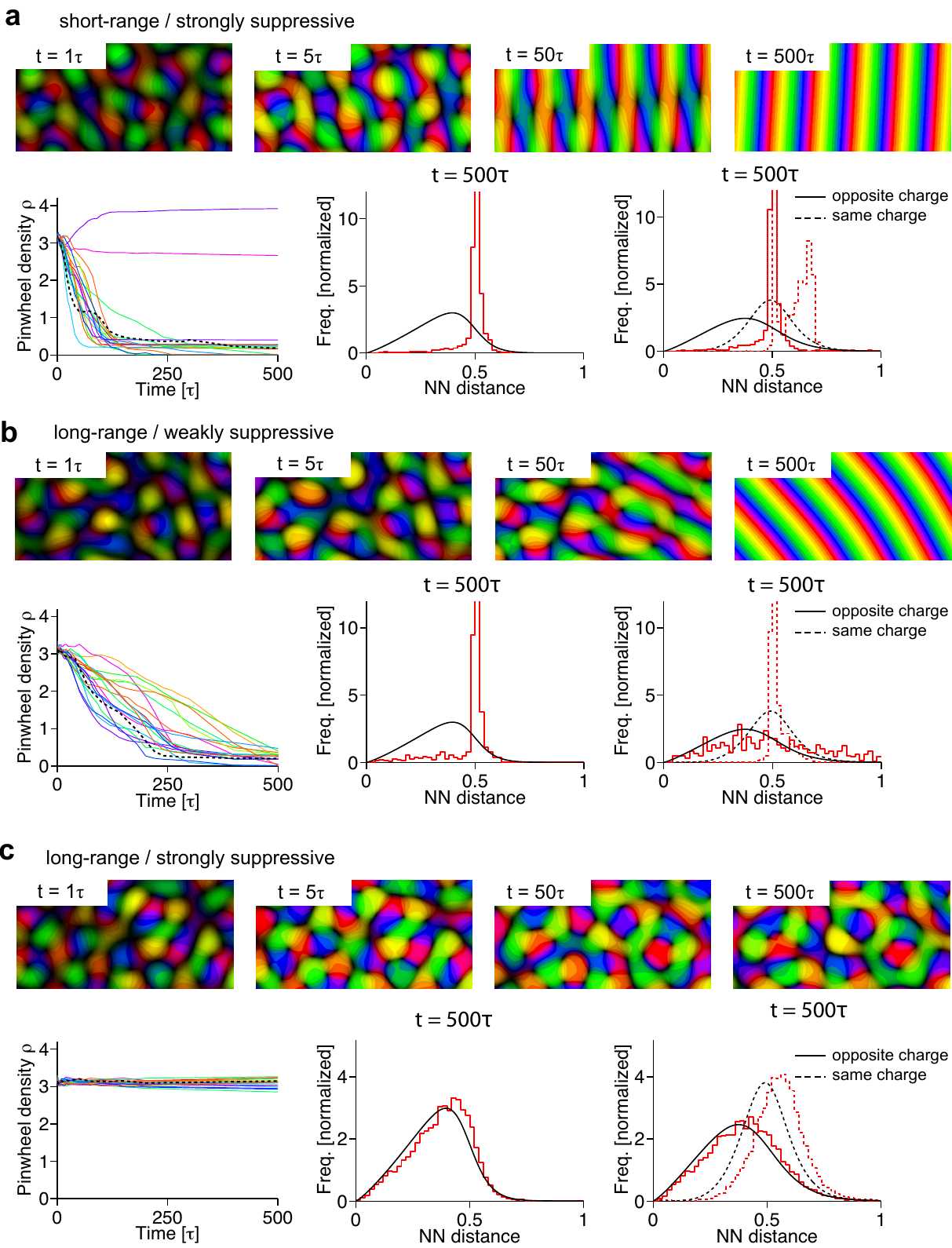}
\caption{Dynamics of the long-range interaction model (\eqref{eq2.7}) with interaction strength decaying as a Gaussian (\ref{Phase-Diagram-Gauss}). (a) Upper row: Snapshots of a numerically obtained solution of the model for short-range strongly suppressive interactions ($g_{sr}=-0.39$, $g_{lr}=-2.04$, $\sigma/\Lambda=0.2$) with weakly orientation-selective random initial condition. Color encodes preferred orientation, brightness encodes selectivity. Lower row, left: Pinwheel density time courses for $N=20$ simulations (colored solid traces, individual simulations; black dashed trace, simulation in upper row; parameters as in upper row). Middle and right: Statistics of nearest neighbor pinwheel distances at $t=500\tau$, averaged over $N=20$ simulations for pinwheels pairs of arbitrary (middle), opposite and equal sign (right) and parameters as in upper row. (b) As a, but for long-range weakly suppressive interactions ($g_{sr}=-0.1$, $g_{lr}=-1.2$, $\sigma/\Lambda=1.7$). (c) As a, but for long-range and strongly suppressive interactions ($g_{sr}=0.53$, $g_{lr}=-2.04$, $\sigma/\Lambda=1.7$). All snapshots are insets from simulations with $22\Lambda x22\Lambda$  aspect ratio on a $128\times128$ mesh. Initial conditions are the same in a, b, and c.}
\label{Dynamics-Gaussian-Model}
\end{figure*}

\fref{Dynamics-Gaussian-Model} depicts the dynamics of the long-range interaction model with Gaussian interactions as well as the pinwheel distance statistics for states reached long after pattern emergence. For strongly suppressive but short-range interactions (\fref[a]{Dynamics-Gaussian-Model}) pinwheels generated during the phase of pattern emergence annihilate quickly during development. The pattern becomes stripe-like. Pinwheel density time courses for individual simulations display a fast decrease toward pinwheel densities around zero. At $t=500\tau$ , the statistics of nearest neighbor pinwheel distances strongly deviates from the experimentally observed curves (\fref[a]{Dynamics-Gaussian-Model}), lower row, middle and right). Pinwheels occur essentially along the domain boundaries between stripes of different orientations. As a consequence, they most frequently have a distance of roughly half the column spacing to their next neighbors. Very similar dynamics arise when the model is considered for long-range but only weakly suppressive interactions (\fref[b]{Dynamics-Gaussian-Model}). This picture completely changes, when the model is considered with strongly-suppressive and long-range interactions (\fref[c]{Dynamics-Gaussian-Model}). Rearrangements after the initial map emergence phase are subtle and pinwheels are present in abundance in the later stages of development. Pinwheel density time courses for individual simulations display little variation. Their values remain close to the experimentally observed value of 3.14 \cite{Kaschube:2010p6548}. At $t=500\tau$ , pinwheel nearest neighbor statistics (\fref[c]{Dynamics-Gaussian-Model}), lower row, middle and right, red lines) match the fits to the experiments from Kaschube et al. \cite{Kaschube:2010p6548} (\fref[c]{Dynamics-Gaussian-Model}, lower row, middle and right, black lines). 

These results not only confirm the results from \cite{Wolf:2005p190}, \cite{Kaschube:2010p6548}. Strongly suppressive long-range interactions are able to stabilize pinwheel-rich OPM layouts during development, with pinwheel-statistics matching the common design found in experimental data. If suppression is not strong enough or, alternatively, interactions are not sufficiently long-range, pinwheels either annihilate in pairs or arrange in periodic crystals. They also corroborate the strong correspondence between the full effective dynamics of the orientation preference pattern given by \eqref{eq1.7} and the corresponding one-parametric limit.

\subsubsection*{Interactions derived from the statistics of long-range horizontal connections}

\begin{figure*}[t]
\includegraphics[width=0.95\textwidth,height=0.8\textheight,keepaspectratio]{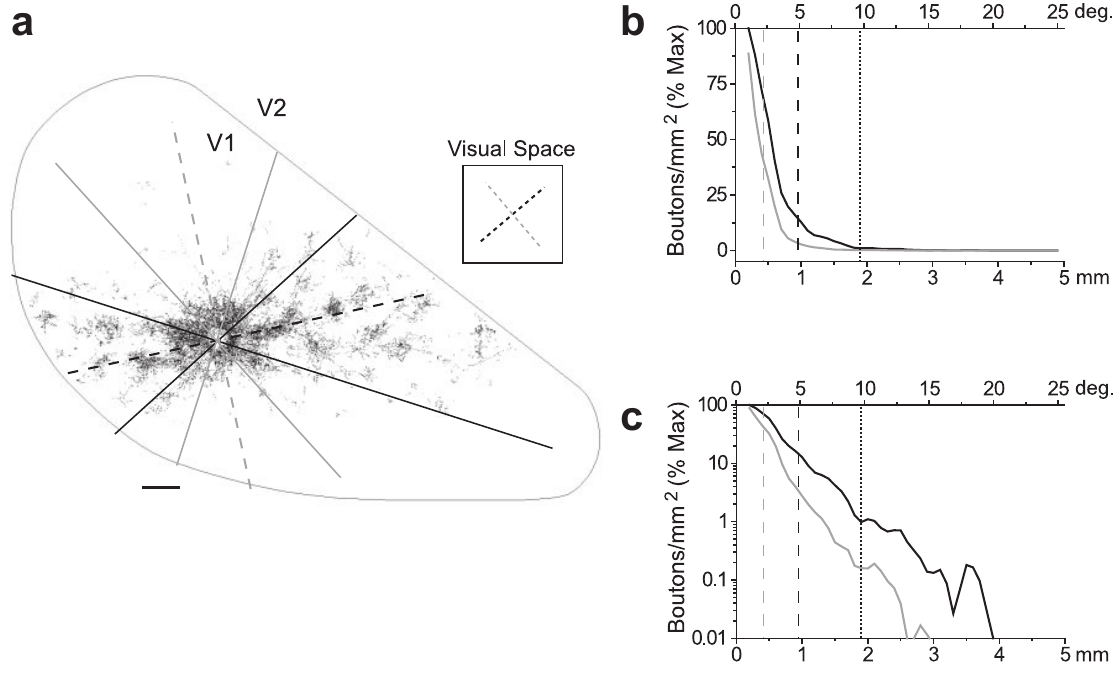}
\caption{Horizontal connections in layer 2/3 of tree shrew V1. (a) A plot of labeled boutons within layer 2/3 of area V1 resulting from a biocytin injection into a site with an orientation preference of 40° (mod. from \cite{Bosking:1997p5557}). The dorsal surface of V1 is outlined. The axes of preferred (40°) and orthogonal (130°) orientation are indicated with black and gray dashed lines, respectively, both in the icon of visual space to the right and translated onto the cortical surface. Solid black and gray lines show the areas over which boutons were counted ($\pm$ 30° from the two axes). Scale bar, 500 $\mu m$. (b) Fall-off in bouton density with distance for the preferred (black) and orthogonal (gray) axes as a percentage of maximum density; distance is shown both in millimeters across cortex and degrees of visual space (average of 10 cases) (mod. from \cite{Chisum:2003p5913}). (c) The same data as b shown with a logarithmic y-scale.}
\label{Horizontal-Connections-in-tree-shrew}
\end{figure*}

\begin{figure*}[t]
\includegraphics[width=0.95\textwidth,height=0.8\textheight,keepaspectratio]{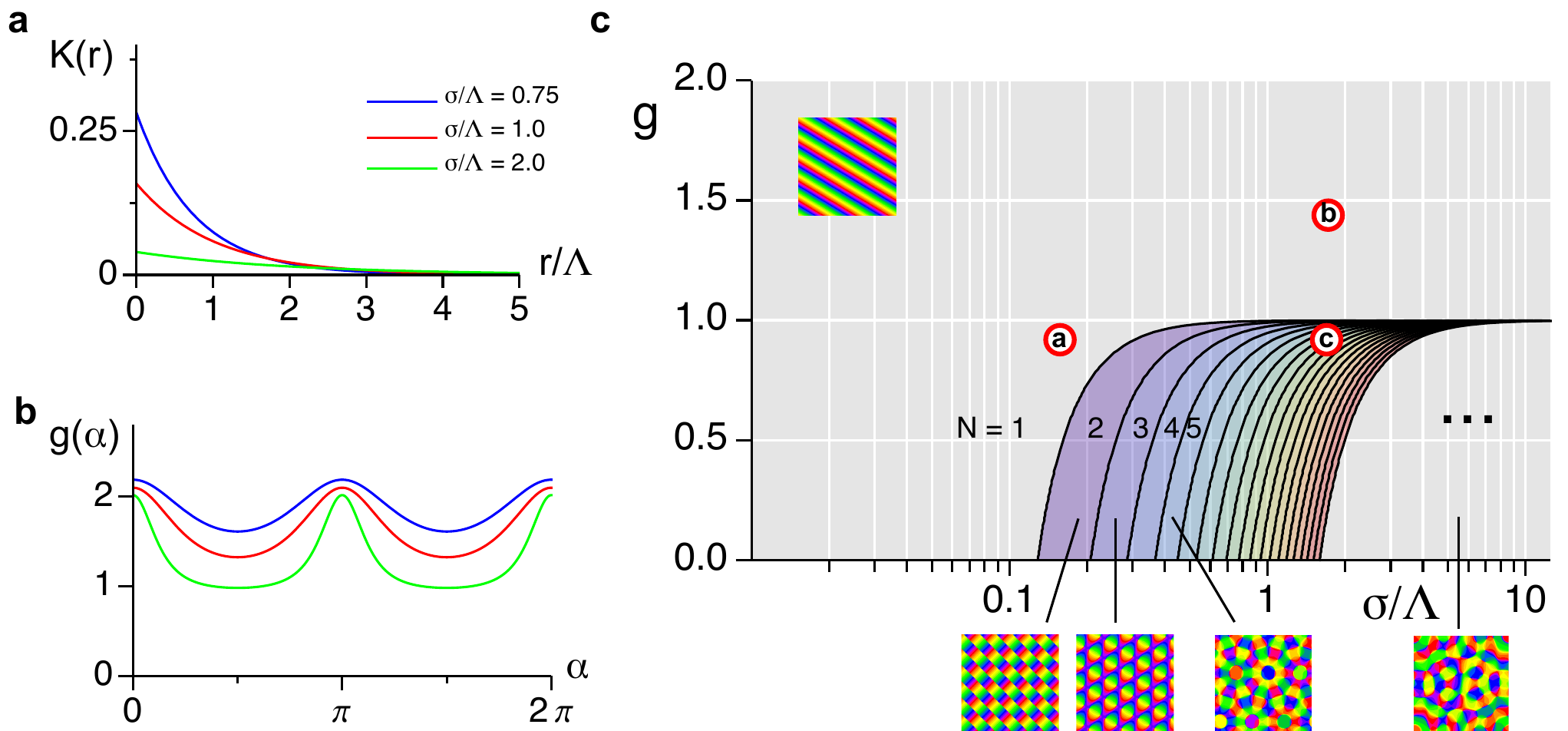}
\caption{Phase diagram of the one-parametric limit of the long-range interaction model with interactions decaying as $K(r)=e^{-r/\gamma}$. (a) Exponentially decaying interaction kernels for different widths $\gamma/\Lambda=0.75$ (blue line), $\gamma/\Lambda=1.0$ (red line), and $\gamma/\Lambda=2.0$ (green line). (b) Angle-dependent interaction functions for different interaction ranges (colors as in a) and $g=0.9$. (c) Phase diagram of the model with exponentially decaying interactions. The graph shows the regions in the $g-\gamma/\Lambda$ -plane in which $n$-ECPs have minimal energy ($n=1-20$, $n>20$ dots). The letters a-c in the phase diagram mark the values of $g$ and $\gamma/\Lambda$  that correspond to the parameters $g_{sr}$, $g_{lr}$ and $\gamma/\Lambda$  at which the numerical solutions in \fref{Dynamics-Gaussian-Model} for the full third-order approximation of the long-range interaction model (\eqref{eq2.7}) were obtained.}
\label{Phase-Diagram-exponential}
\end{figure*}

The assumption in \cite{Wolf:2005p190}, \cite{Kaschube:2010p6548} of long-range interactions spatially decaying as a Gaussian function was introduced ad hoc, mainly for reasons of analytical tractability. We now consider a different functional form for the long-range interactions which is derived from the statistics of synaptic connections of the system of tangential connections in V1. The resulting model will turn out to be equally analytically tractable.

In a seminal publication in 1997, Bosking et al. analyzed the arrangement of orientation maps and horizontal connections in tree shrew striate cortex by combining optical imaging of intrinsic signals with small injections of biocytin \cite{Bosking:1997p5557}. The biocytin injections resulted in the labeling of neuronal processes and boutons of a small number of cell bodies thereby revealing the prominent long-range patchy connectivity. \fref[a]{Horizontal-Connections-in-tree-shrew} shows the labeling obtained in a representative example of such an experiment. Chisum et al. then quantitatively analyzed these data to assess the statistics of the bouton density in relation to receptive field properties in V1 as well as cortical distances \cite{Chisum:2003p5913}. In particular, these authors analyzed the number of boutons as a function of cortical distance (\fref[b]{Horizontal-Connections-in-tree-shrew}, \fref[c]{Horizontal-Connections-in-tree-shrew}). As can be inferred from the semi-logarithmic plot in \fref[c]{Horizontal-Connections-in-tree-shrew}, the density decays roughly exponentially $\sim\exp\left(-r/\gamma\right)$ (see also \cite{Ruthazer:1996p8152}). It seems therefore promising to consider a model with exponentially decaying long-range interactions \fref[a]{Phase-Diagram-exponential}:

\begin{equation}
    K(r)=\frac{e^{-r/\gamma}}{2\pi\gamma^{2}}
\end{equation}

The Hankel transform $F_{0}(k)$ of this kernel then is given by $F_{0}(k)=(1+k^{2}\gamma^{2})^{-3/2}$ and, hence, according to \eqref{g function definition 1}, the angle-dependent interaction function $g(\alpha)$ of the one-parametric limit of the model reads
\begin{widetext}
\begin{equation}
    g(\alpha)	=	g+(2-g)\left((1+2k_{c}^{2}\gamma^{2}(1-\cos\alpha))^{-3/2}+(1+2k_{c}^{2}\gamma^{2}(1+\cos\alpha))^{-3/2}\right)\,.
\end{equation}
\end{widetext}

This function is plotted in \fref[b]{Dynamics-Gaussian-Model} for different interaction ranges. Again, it depends on only two variables, namely the coupling parameter $g$ and the interaction range $\gamma/\Lambda$  which, like in the Gaussian case, enables the calculation of a two-dimensional phase diagram. This phase diagram is depicted in \fref[c]{Dynamics-Gaussian-Model}. It is virtually indistinguishable from the phase diagram obtained in the Gaussian case (\fref[c]{Phase-Diagram-Gauss}). Again, whereas for $g>1$ and for short-range interactions pinwheel-free stripe patterns exhibit minimal energy, they lose stability for g<1 and sufficiently large $\gamma/\Lambda$. Aperiodic $n$-ECPs with several active modes exhibit minimal energy in this regime. With the data obtained by Bosking et al., one can roughly estimate the decay constant $\gamma$  for the bouton density as a function of cortical distance in tree shrew V1 with $\gamma\approx\Lambda$  (for the preferred orientation). Surprisingly, this value perfectly fits into a regime, where aperiodic pinwheel-rich orientation preference patterns realizing the experimentally observed common design are predicted by the model.

Strong similarity with the Gaussian case is also observed in the numerically obtained solutions. For strongly suppressive but short-range interactions (\fref[a]{Dynamics-Gaussian-Model}) as well as weakly suppressive long-range interactions (\fref[b]{Dynamics-Gaussian-Model}), pinwheels generated during the phase of pattern emergence annihilate quickly during subsequent simulation stages. Pinwheel density time courses for individual simulations display a fast decrease towards almost zero pinwheel densities (\fref[a]{Dynamics-Gaussian-Model},\fref[b]{Dynamics-Gaussian-Model}, lower rows, left) and the patterns become stripe-like. The statistics of nearest neighbor pinwheel distances exhibits strong peaks at a distance of roughly half the column spacing to their next neighbors (\fref[a]{Dynamics-Gaussian-Model},\fref[b]{Dynamics-Gaussian-Model}, lower rows, middle and right). Only when the model is considered with strongly suppressive and long-range exponentially decaying interactions (\fref[c]{Dynamics-Gaussian-Model}) pinwheels are present in abundance in the later simulation stages. Pinwheel density time courses remain close to the experimentally observed value of 3.14 and pinwheel nearest neighbor statistics at $t=500\tau$  agree well with experimental data (\fref[c]{Dynamics-Gaussian-Model}, lower row, middle and right, red lines).

In summary, the model behaviors for Gaussian and exponential interactions are strikingly similar. Neither in the phase diagram of the one-parametric limit nor in the dynamics of orientation preference patterns, substantial differences could be observed.

\begin{figure*}[p]
\includegraphics[width=\textwidth,height=0.75\textheight,keepaspectratio]{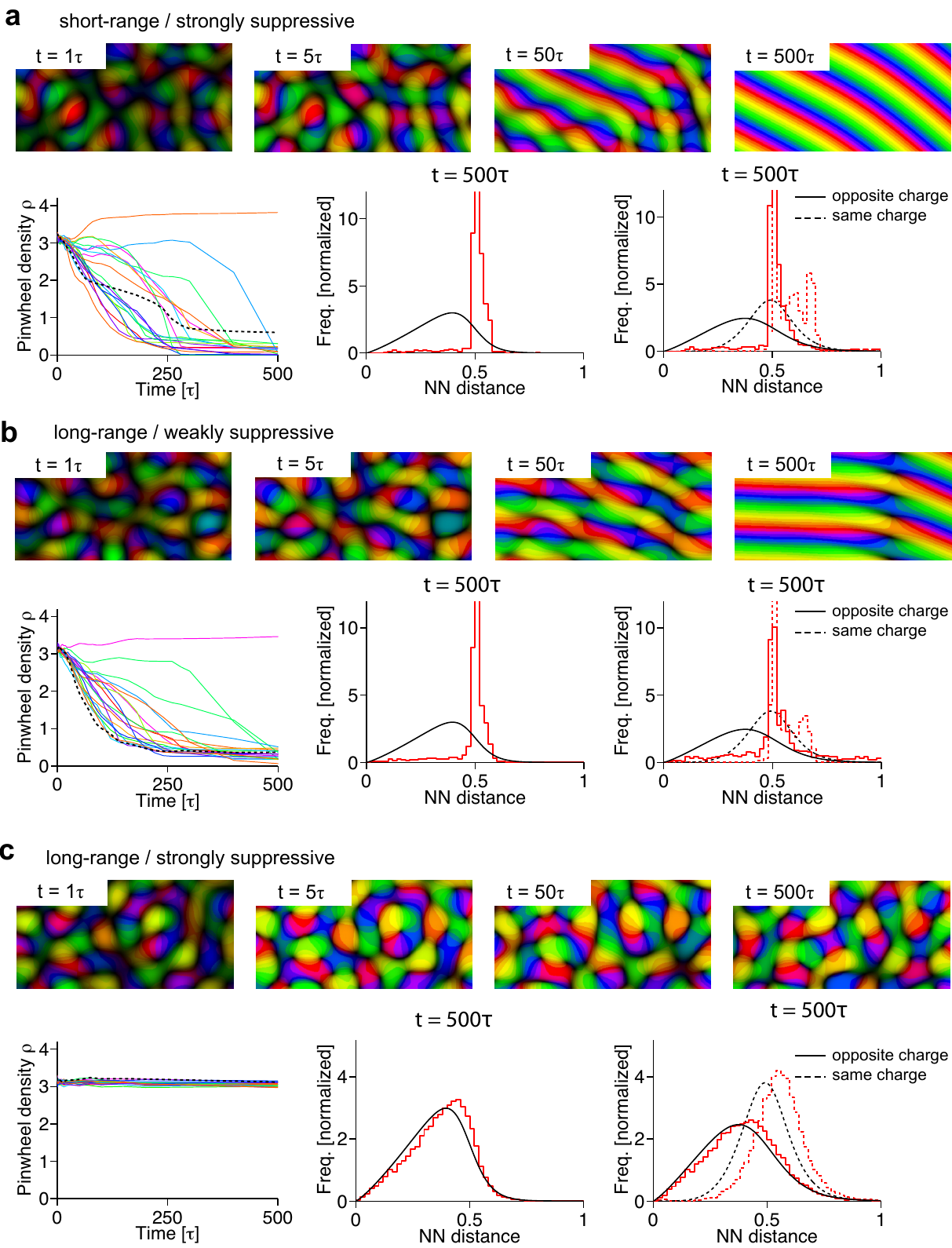}
\caption{Dynamics of the long-range interaction model (\eqref{eq2.7}) with exponentially decaying interactions (\fref{Phase-Diagram-exponential}). (a) Upper row: Snapshots of a numerically obtained solution of the model for short-range strongly suppressive interactions ($g_{sr}=-0.23$, $g_{lr}=-2.1$, $\gamma/\Lambda=0.15$) with weakly orientation-selective random initial condition. Lower row, left: Pinwheel density time courses for $N=20$ simulations (colored solid traces, individual simulations; black dashed trace, simulation in upper row; parameters as in upper row). Middle and right: Statistics of nearest neighbor pinwheel distances at $t=500\tau$, averaged over $N=20$ simulations for pinwheels pairs of arbitrary (middle), opposite and equal sign (right) and parameters as in upper row. (b) As a, but for long-range weakly suppressive interactions ($g_{sr}=-0.1$, $g_{lr}=-1.2$, $\gamma/\Lambda=2.2$). (c) As a, but for long-range and strongly suppressive interactions ($g_{sr}=0.53$, $g_{lr}=-2.04$, $\gamma/\Lambda=2.2$). All snapshots are insets from simulations with $22\Lambda \times22\Lambda$  aspect ratio on a $128\times128$ mesh. Initial conditions are the same in a, b, and c.}
\label{Exponential-Model-Dynamics}
\end{figure*}

\subsubsection*{Non-orientation-selective local connectivity}

\begin{figure*}[t]
\includegraphics[width=\textwidth]{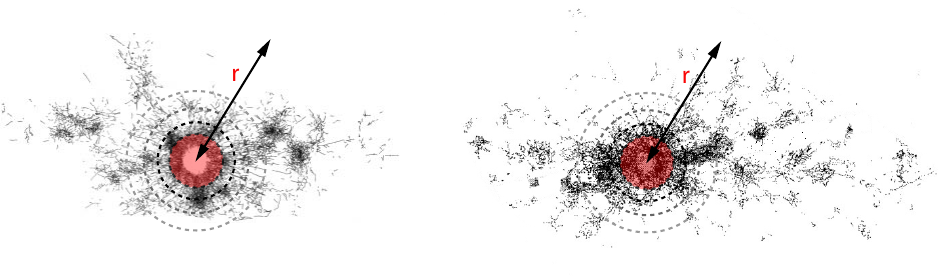}
\caption{Plots of labeled boutons within layer 2/3 of resulting from a biocytin injection in ferret (left, mod. from \cite{White:2001p6452}) and tree shrew (right, mod. from \cite{Bosking:1997p5557}) area V1. The local bouton densities within the red regions appear isotropic and connectivity at short distances may not depend on the difference in preferred orientation between connected sites.}
\label{Illustration-of-the-non-orientation-selective}
\end{figure*}

\begin{figure*}[t]
\includegraphics[width=\textwidth]{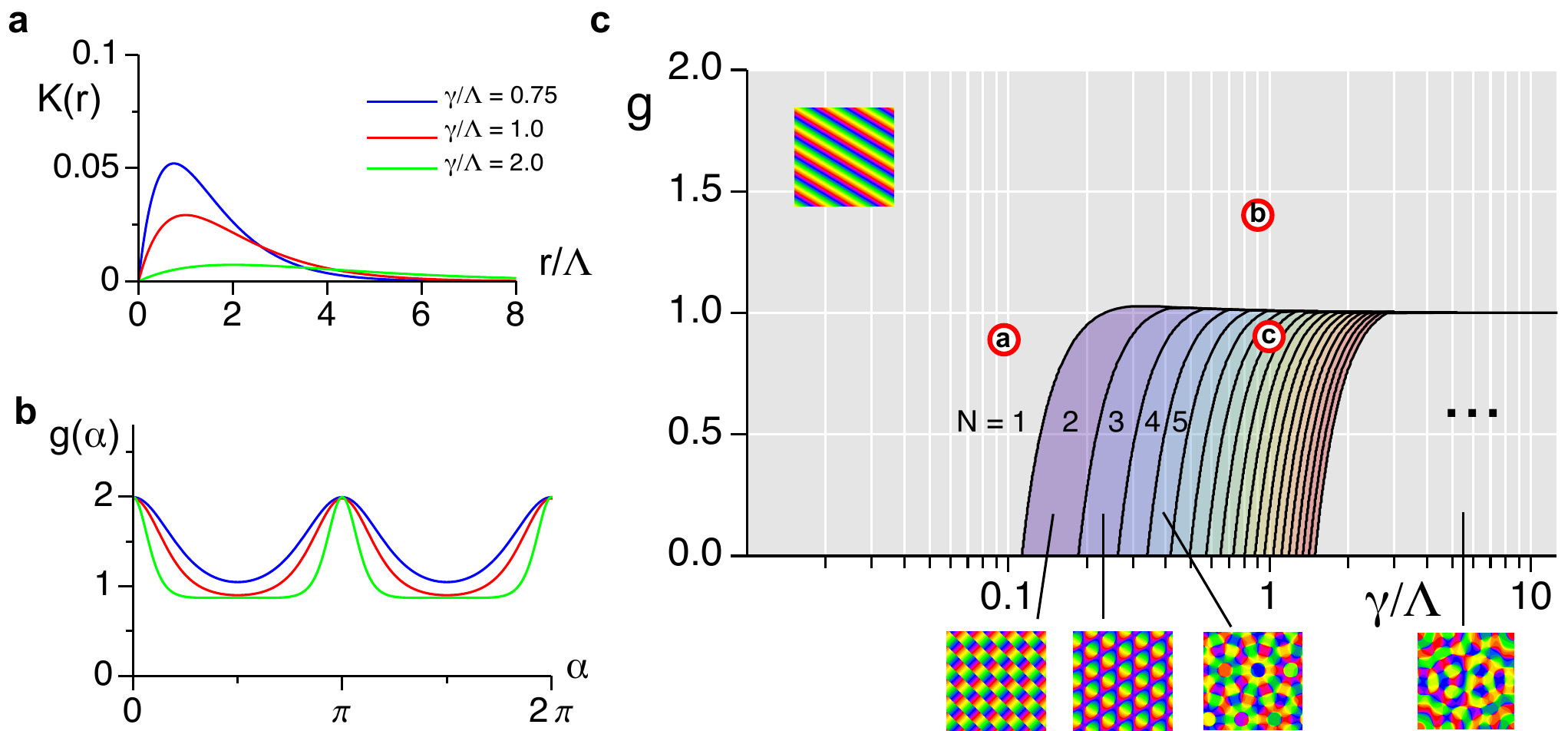}
\caption{Phase diagram of the one-parametric limit of the long-range interaction model (\eqref{eq2.7}) with locally non-orientation-selective interactions. (a) Interaction kernels (Eq. [eq:Kernel-short-range-non-orientation-selective]) for different interaction ranges $\gamma/\Lambda=0.75$ (blue line), $\gamma/\Lambda=1.0$ (red line), and $\gamma/\Lambda=2.0$ (green line). (b) Angle-dependent interaction functions for different interaction ranges (colors as in a) and $g=0.9$. (c) Phase diagram of the model. The graph shows the regions in the $g$-$\gamma/\Lambda$ -plane in which $n$-ECPs have minimal energy ($n=1-20$, $n>20$ dots). The letters a-c in the phase diagram mark the values of $g$ and $\gamma/\Lambda$  that correspond to the parameters $g_{sr}$, $g_{lr}$, and $\gamma/\Lambda$  at which the numerical solutions in Fig. [fig:Dynamics-rTimesExpMinusR-Model] for the full third-order approximation of the long-range interaction model (\eqref{eq2.7}) were obtained.}
\label{r-to-the-one-times}
\end{figure*}

So far, we have examined two types of biologically plausible orientation-selective interactions which mainly differed in their spatial asymptotic behavior. Common to both of these long-range interactions considered is that they most strongly connected sites at short distances. It is however unclear at present and also difficult to extract from biocytin labeling experiments due to the extremely high labeling density close to the injections sites, to which extent the connections to nearby sites are in fact orientation-selective at all. \fref{Illustration-of-the-non-orientation-selective} illustrates this point for two different bouton-labeling experiments in ferret and tree shrew visual cortex (redrawn from \cite{White:2001p6452} and \cite{Bosking:1997p5557}). While at large distances from the injection site (center of the red region), bouton density exhibits clear patches, bouton density close to the injection site appears rather be isotropic and, thus, non-orientation-selective. 

To investigate the influence of this potential feature of the system of tangential connections, we now consider an analytically tractable model in which the Kernel $K(r)$ vanishes at $r=0$, namely 
\begin{equation}
    K(r)=\frac{1}{2\pi\gamma^{2}\Gamma(m+1)}\left(\frac{r}{\gamma}\right)^{m-1}e^{-r/\gamma}\,.
\label{kernel short range non orientation selective}
\end{equation}

Local interactions in such a model are exclusively mediated by the linear term $L_{SH}$ and the nonlinear term $\sim|z(\mathbf{x})|^{2}z(\mathbf{x})$ in \eqref{eq1.7}. These interactions are independent of the local differences in the preferred angle. As for the other two model instances, $\gamma$  mediates the range of the long-range interactions. For large distances, interactions still decay exponentially as suggested by the bouton density analysis of Chisum et al. (\cite{Chisum:2003p5913}, \fref{Horizontal-Connections-in-tree-shrew}).

For $m=2,3,\dots$ , the angle-dependent interaction functions of the one-parametric limit can be computed analytically and read
\begin{widetext}
\begin{equation}
\begin{split}
    g(\alpha)&=g+(2-g)\left(\frac{1}{(1+2k_{c}^{2}\gamma^{2}(1-\cos\alpha))^{1/2m+1/2}}P_{m}\left[\frac{1}{(1+2k_{c}^{2}\gamma^{2}(1-\cos\alpha))^{1/2}}\right]\right.\\&\left.+\frac{1}{(1+2k_{c}^{2}\gamma^{2}(1+\cos\alpha))^{1/2m+1/2}}P_{m}\left[\frac{1}{(1+2k_{c}^{2}\gamma^{2}(1+\cos\alpha))^{1/2}}\right]\right)\,,
\end{split}
\end{equation}
\end{widetext}
where $P_{m}(x)$ denotes the Legendre polynomial of $m$th-degree. Note that it is possible to generalize this model to arbitrary $m\in\mathbb{R}^{+}$. However, no analytical results regarding the angle-dependent interaction functions can be obtained in this case. In the following, we focus on the case $m=1$

\begin{figure*}[t]
\includegraphics[width=\textwidth,height=0.75\textheight,keepaspectratio]{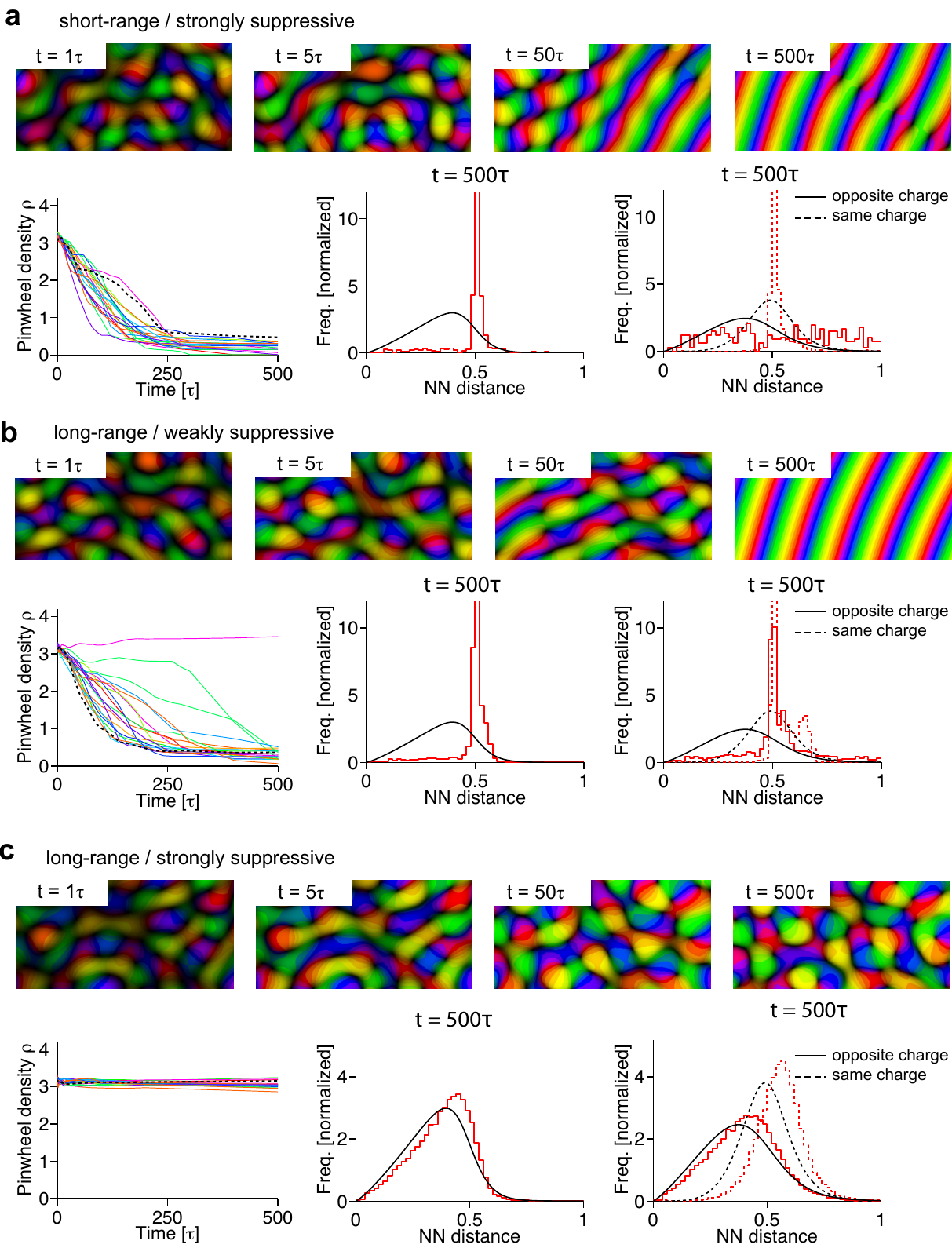}
\caption{Dynamics of the long-range interaction model with non-orientation-selective short-range interactions (\fref{r-to-the-one-times}). (a) Upper row: Snapshots of a numerically obtained solution of the model Equation \eqref{eq2.7} for short-range strongly suppressive interactions ($g_{sr}=-0.23$, $g_{lr}=-2.1$, $\gamma=0.15$) with weakly orientation-selective random initial condition. Lower row, left: Pinwheel density time courses for $N=20$ simulations (left, gray traces, individual simulations; black trace, simulation in upper row; parameters as in upper row). Middle and right: Statistics of nearest neighbor pinwheel distances at $t=500\tau$, averaged over $N=20$ simulations for pinwheels pairs of arbitrary (middle), opposite and equal sign (right) and parameters as in upper row. (b) As a, but for long-range weakly suppressive interactions ($g_{sr}=-0.1$, $g_{lr}=-1.2$, $\gamma=2.2$). (c) As a, but for long-range and strongly suppressive interactions ($g_{sr}=0.53$, $g_{lr}=-2.04$, $\gamma=2.2$). All snapshots are insets from simulations with $22\Lambda \times22\Lambda$  aspect ratio on a $128\times128$ mesh. Initial conditions are the same in a, b, and c.}
\label{DYnamics r times exp minus r model}
\end{figure*}

The kernel $K(r)$ for $m=1$ is depicted in \fref[a]{r-to-the-one-times} for various values of the parameter $\gamma$. The angle-dependent interaction function $g(\alpha)$ for this model is plotted in \fref[b]{r-to-the-one-times} for different interaction ranges $\gamma$. This function is again very similar to the ones of the previously considered models (\fref[b]{Phase-Diagram-Gauss},\fref[b]{Phase-Diagram-exponential}). The same holds for the phase diagram \fref[c]{r-to-the-one-times}. Again, whereas for $g>1$ and for short-range interactions pinwheel-free stripe patterns exhibit minimal energy, they lose stability for g<1 and sufficiently large $\gamma$. Aperiodic $n$-ECPs with several active modes exhibit minimal energy in this regime. Finally, as \fref{DYnamics r times exp minus r model} shows, the dynamics of the model with only non-orientation-selective local connections is very similar to the model instances considered above. 

\subsubsection*{Power-law interactions mediated by visual input?}

\begin{figure*}[t]
\includegraphics[width=\textwidth]{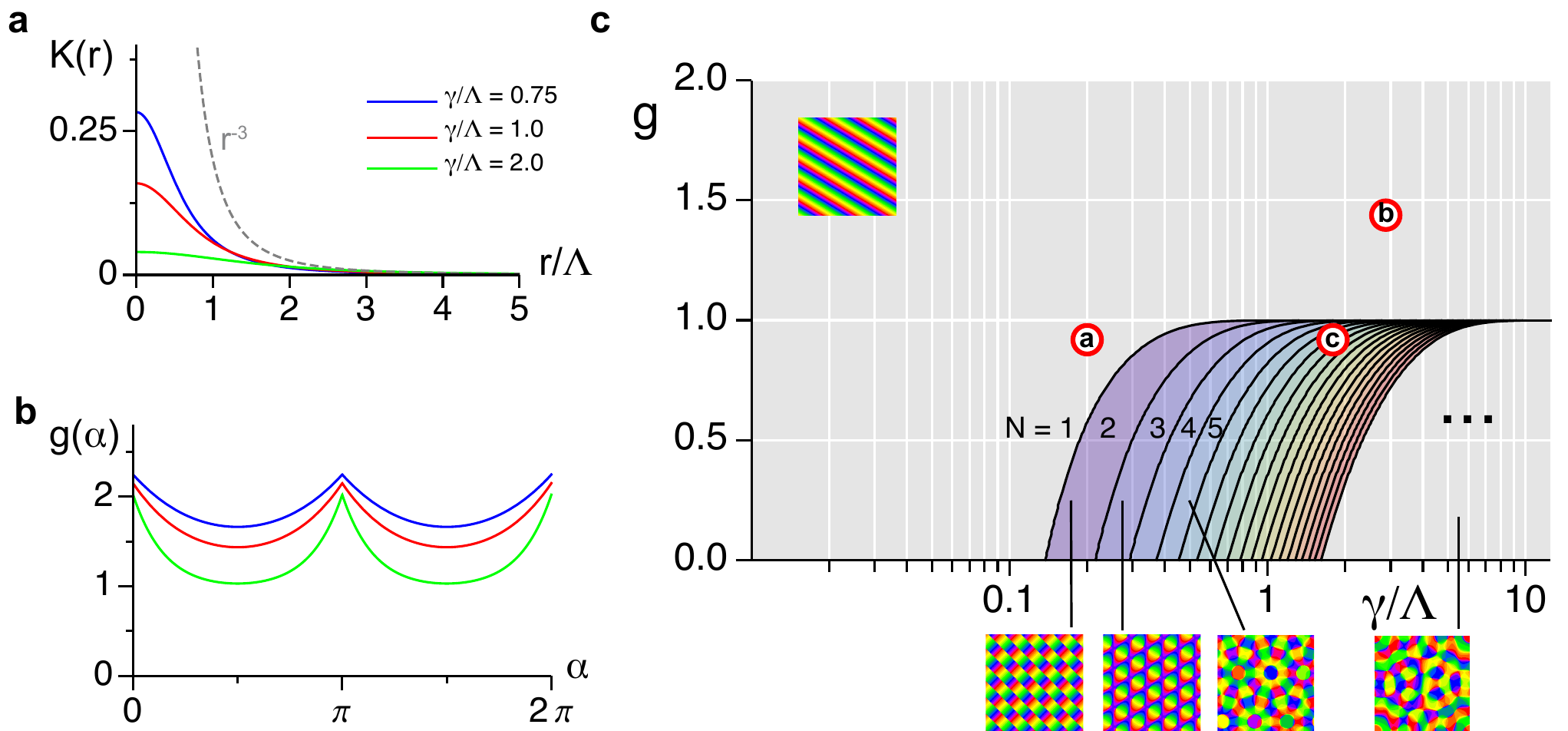}
\caption{Phase diagram of the one-parametric limit of the long-range interaction model with interactions decaying as $r^{-3}$. (a) Interaction kernels decaying as $r^{-3}$ for different interaction ranges $\gamma/\Lambda=0.75$ (blue line), $\gamma/\Lambda=1.0$ (red line), and $\gamma/\Lambda=2.0$ (green line). (b) Angle-dependent interaction functions for different interaction ranges (colors as in a) and $g=0.9$. (c) Phase diagram of the model. The graph shows the regions in the $g$-$\gamma/\Lambda$ -plane in which $n$-ECPs have minimal energy ($n=1-20$, $n>20$ dots). The letters a-c in the phase diagram mark the values of $g$ and $\gamma/\Lambda$  that correspond to the parameters $g_{sr}$, $g_{lr}$, and $\gamma/\Lambda$  at which the numerical solutions in \fref{dynamics powerlawminusthree model} for the full third-order approximation of the long-range interaction model (\eqref{eq2.7}) were obtained.}
\label{r-to the minus three}
\end{figure*}

So far, we have investigated two biologically plausible types of long-range interactions, Gaussian and exponential decay. We have shown that both types of interaction lead to virtually indistinguishable dynamics and phase diagrams. The functional form of these interactions was, in particular in the exponential case, inspired by the statistics of the system of long-range tangential intracortical connections. The class of pattern formation theories considered in this chapter, however, is so general that it can also be applied to study alternative mechanisms by which long-range interaction could be mediated. One such mechanism is an interaction mediated by long-range spatial correlations in the input patterns which activate the primary visual cortex during map development. The pattern of activity evoked by visual experience has been shown to affect the architecture of intracortical circuits and to be a critical factor in the maturation of orientation selectivity in the developing visual cortex \cite{White:2001p6452}. In fact, abnormal patterns of visually driven activity are far more disruptive to the maturation of orientation-selective responses than the total absence of visually driven activity \cite{White:2001p6452}, \cite{White:2007p220}. The normal visual inputs patterns to V1 are elicited by natural scenes. The spatial statistics of natural scenes might therefore be a crucial determinant to understand visual cortical development. In fact, there is recent evidence that visual cortical activity becomes progressively better matched to the statistics of natural stimuli but not to simplistic artificial stimulus ensembles \cite{Berkes:2011p8148}. The statistics of natural images has been shown to exhibit long-range scale-free spatial correlations decaying with power-law dependance \cite{Ruderman:1994p4887}, \cite{Sigman:2001p1889}, \cite{Simoncelli:2001p6282}, \cite{Simoncelli:2003p4888}. In view of this, it seems worthwhile investigating whether realistic OPM layouts can as well be stabilized by interactions decaying as power-laws. In the following, we study two analytically tractable model instances in which interactions decay as either $\sim r^{-3}$ or $\sim r^{-4}$ for sufficiently large interaction ranges.

The first model instance we consider is a model with long-range interactions of the form

\begin{equation}
    K(r)=\frac{1}{2\pi\gamma^{2}}\left(1+\left(\frac{r}{\gamma}\right)^{2}\right)^{-3/2}\,.
\end{equation}

Similarly to the exponential decay, the parameter $\gamma$  determines the range of interactions. For large distance, these interactions decay asymptotically proportionally to $\sim r^{-3}$ \fref[a]{r-to the minus three}. The angle-dependent interaction function $g(\alpha)$ of the one-parametric model limit according to Equation [eq:g-function-one-parametric-limit] then reads
\begin{widetext}
\begin{equation}
    g(\alpha)	=	g+(2-g)\left(e^{-k_{c}\sqrt{2(1-\cos\alpha)}\gamma}+e^{-k_{c}\sqrt{2(1+\cos\alpha)}\gamma}\right)\,.
\end{equation}
\end{widetext}

\begin{figure*}[p]
\includegraphics[width=\textwidth,height=0.75\textheight,keepaspectratio]{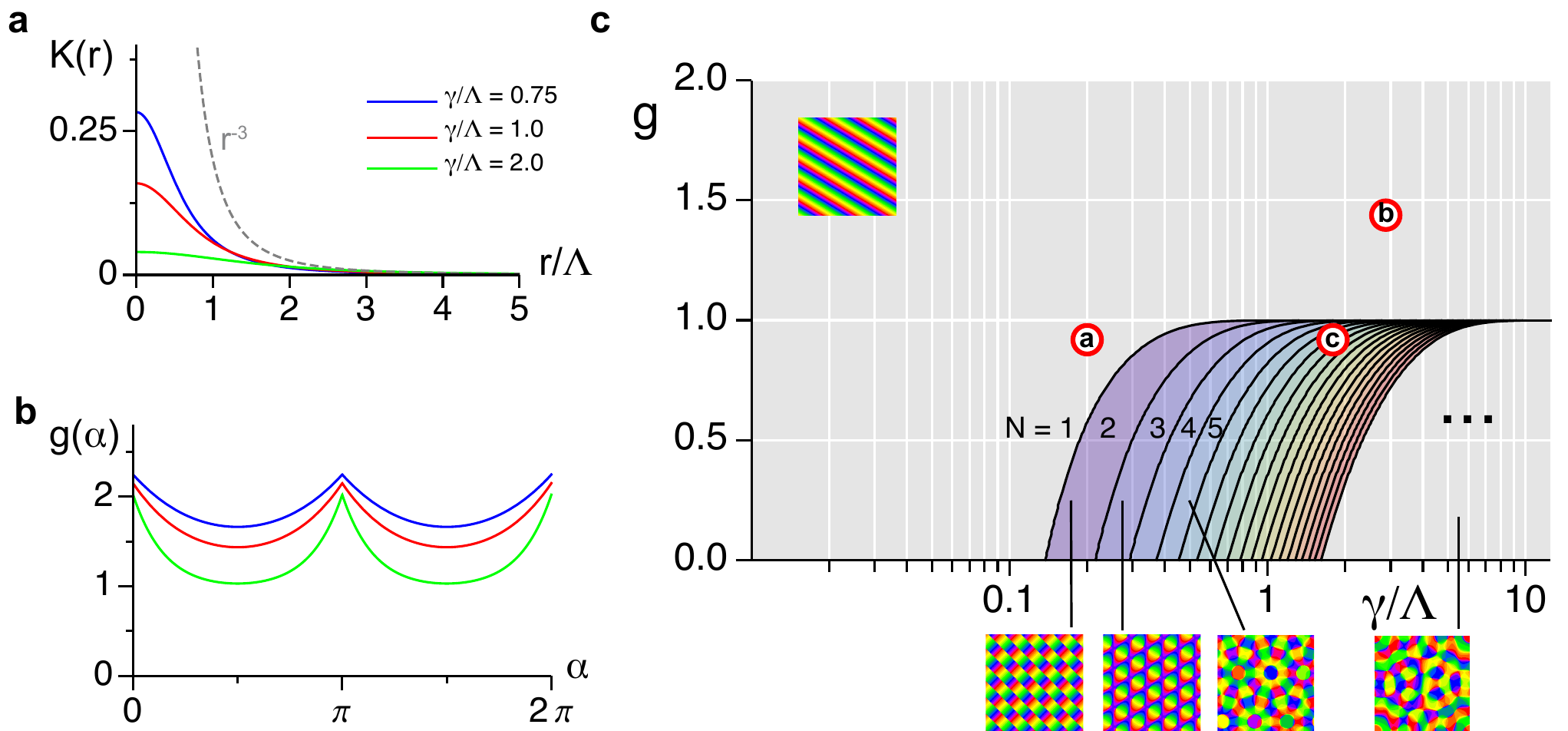}
\caption{Dynamics of the long-range interaction model (\eqref{eq2.7}) with interaction strength decaying as $r^{-3}$ (\fref{r-to the minus three}). (a) Upper row: Snapshots of a numerically obtained solution of the model for short-range strongly suppressive interactions ($g_{sr}=-0.05$, $g_{lr}=-2.04$, $\gamma/\Lambda=0.2$) with weakly orientation-selective random initial condition. Lower row, left: Pinwheel density time courses for $N=20$ simulations (colored solid traces, individual simulations; black dashed trace, simulation in upper row; parameters as in upper row). Middle and right: Statistics of nearest neighbor pinwheel distances at $t=500\tau$, averaged over $N=20$ simulations for pinwheels pairs of arbitrary (middle), opposite and equal sign (right) and parameters as in upper row. (b) As a, but for long-range weakly suppressive interactions ($g_{sr}=-0.1$, $g_{lr}=-1.2$, $\gamma/\Lambda=3.0$). (c) As a, but for long-range and strongly suppressive interactions ($g_{sr}=0.55$, $g_{lr}=-2.04$, $\gamma/\Lambda=2.2$). All snapshots are insets from simulations with $22\Lambda \times22\Lambda$  aspect ratio on a $128\times128$ mesh. Initial conditions are the same in a, b, and c.}
\label{dynamics powerlawminusthree model}
\end{figure*}

This function is plotted in \fref[b]{r-to the minus three} for different interaction ranges. It bears close resemblance with the angle-dependent interaction functions for Gaussian and exponentially decaying interaction (\fref[b]{Phase-Diagram-Gauss}, \fref[b]{Exponential-Model-Dynamics}, \fref[b]{Phase-Diagram-exponential}, and \fref[b]{r-to-the-one-times}). This similarity also manifests itself in the 2-dimensional phase diagram of the model (\fref[c]{r-to the minus three}). It is strikingly similar to the phase diagram obtained in the Gaussian (\fref[c]{Phase-Diagram-Gauss}) as well as the exponential cases (\fref[c]{Exponential-Model-Dynamics}, \fref[c]{DYnamics r times exp minus r model}). In the same line, as Figure \fref{dynamics powerlawminusthree model} illustrates, the dynamics of the model with power-law interactions $\sim r^{-3}$ is also not different from the three model instances considered above.

\begin{figure*}[t]
\includegraphics[width=\textwidth]{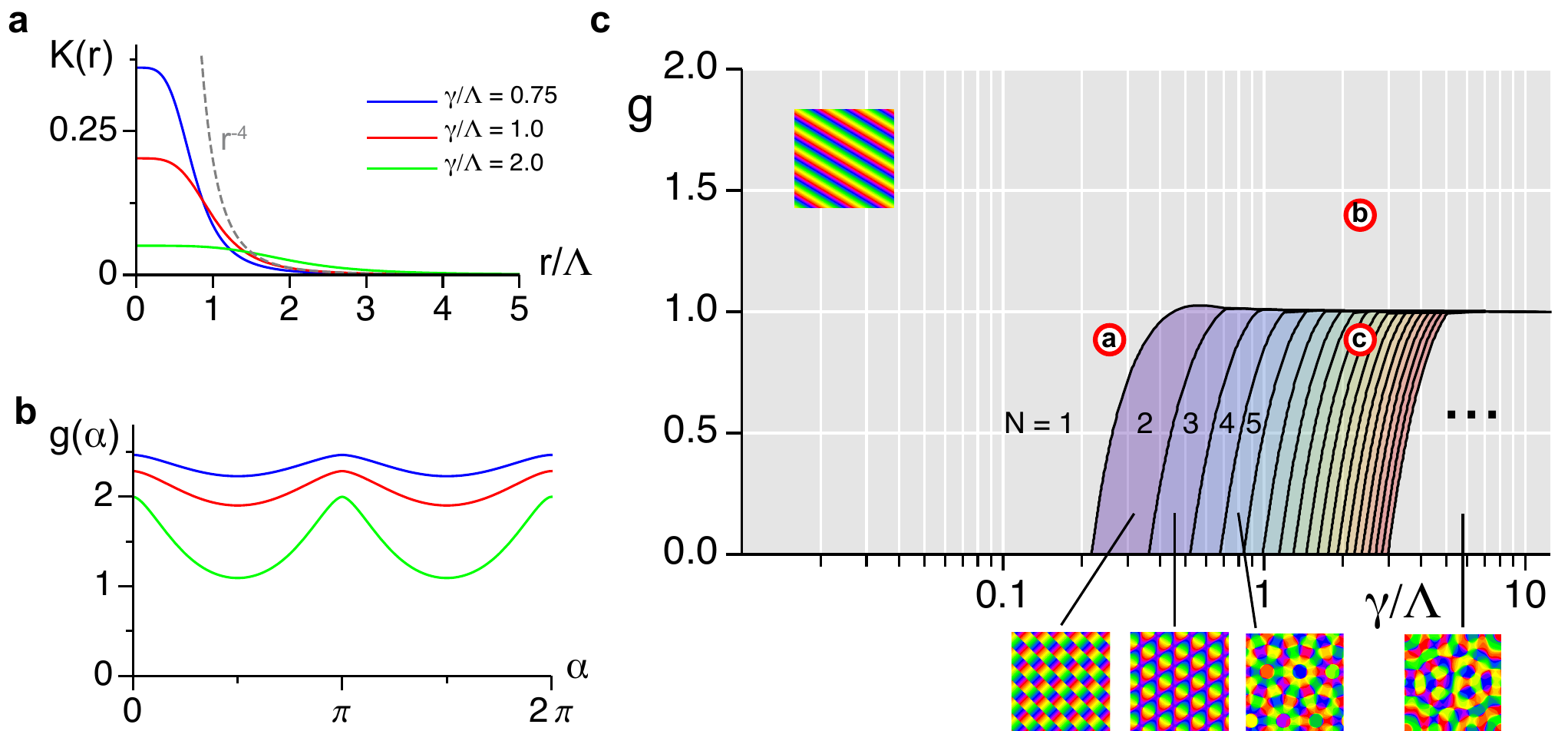}
\caption{Phase diagram of the one-parametric limit of the long-range interaction model with interactions decaying as $r^{-4}$. (a) Interaction kernels decaying as $r^{-4}$ for different interaction ranges $\gamma/\Lambda=0.75$ (blue line), $\gamma/\Lambda=1.0$ (red line), and $\gamma/\Lambda=2.04$ (green line). (b) Angle-dependent interaction functions for different interaction ranges (colors as in a) and $g=0.9$. (c) Phase diagram of the model. The graph shows the regions in the $g$-$\gamma/\Lambda$ -plane in which $n$-ECPs have minimal energy ($n=1-20$, $n>20$ dots). The letters a-c in the phase diagram mark the values of $g$ and $\gamma/\Lambda$  that correspond to the parameters $g_{sr}$, $g_{lr}$, and $\gamma/\Lambda$  at which the numerical solutions in \fref{dynamics powerlawminus four model} for the full third-order approximation of the long-range-interaction model (\eqref{eq2.7}) were obtained.}
\label{phase diagram r to the minus four}
\end{figure*}

The second analytically tractable model instance with power-law interactions which we consider is defined by a kernel

\begin{equation}
    K(r)=\frac{2}{\pi^{2}\gamma^{2}}\left(1+\left(\frac{r}{\gamma}\right)^{4}\right)^{-1}
\end{equation}

for the spatial decay of interactions. The parameter $\gamma$  determines the range of interactions (\fref[a]{phase diagram r to the minus four}). For large distance, these interactions decay asymptotically proportionally to $\sim r^{-4}$. The angle-dependent interaction function of the one-parametric limit of this model reads
\begin{widetext}
\begin{equation}
    g(\alpha)	=	g-(2-g)\frac{4}{\pi}\left(\text{kei}_{0}(\gamma k_{c}\sqrt{2(1-\cos\alpha)}))+\text{kei}_{0}(\gamma k_{c}\sqrt{2(1+\cos\alpha)}))\right)\,,
\end{equation}
\end{widetext}

where $\textnormal{kei}_{0}(x)$ denotes the Kelvin function of zeroth order, i.e. the imaginary part of $K_{0}\left(x\,e^{i3\pi/4}\right)$, where $K_{0}(z)$ is the zeroth-order modified Bessel function of the second kind. This function is plotted in \fref[b]{phase diagram r to the minus four} for different interaction ranges. As expected from the results obtained so far, the 2-dimensional phase diagram of the model (\fref[c]{phase diagram r to the minus four}) is very similar to the phase diagram obtained in the Gaussian (\fref[c]{Phase-Diagram-Gauss}), the exponential case (\fref[c]{Exponential-Model-Dynamics}) as well as the $\sim r^{-3}$-case (\fref[c]{phase diagram r to the minus four}). As depicted in \fref{dynamics powerlawminusthree model}, the dynamics of the model with power-law interaction $\sim r^{-4}$ is not different from the four previously considered model instances.

\begin{figure*}[t]
\includegraphics[width=\textwidth,height=0.75\textheight,keepaspectratio]{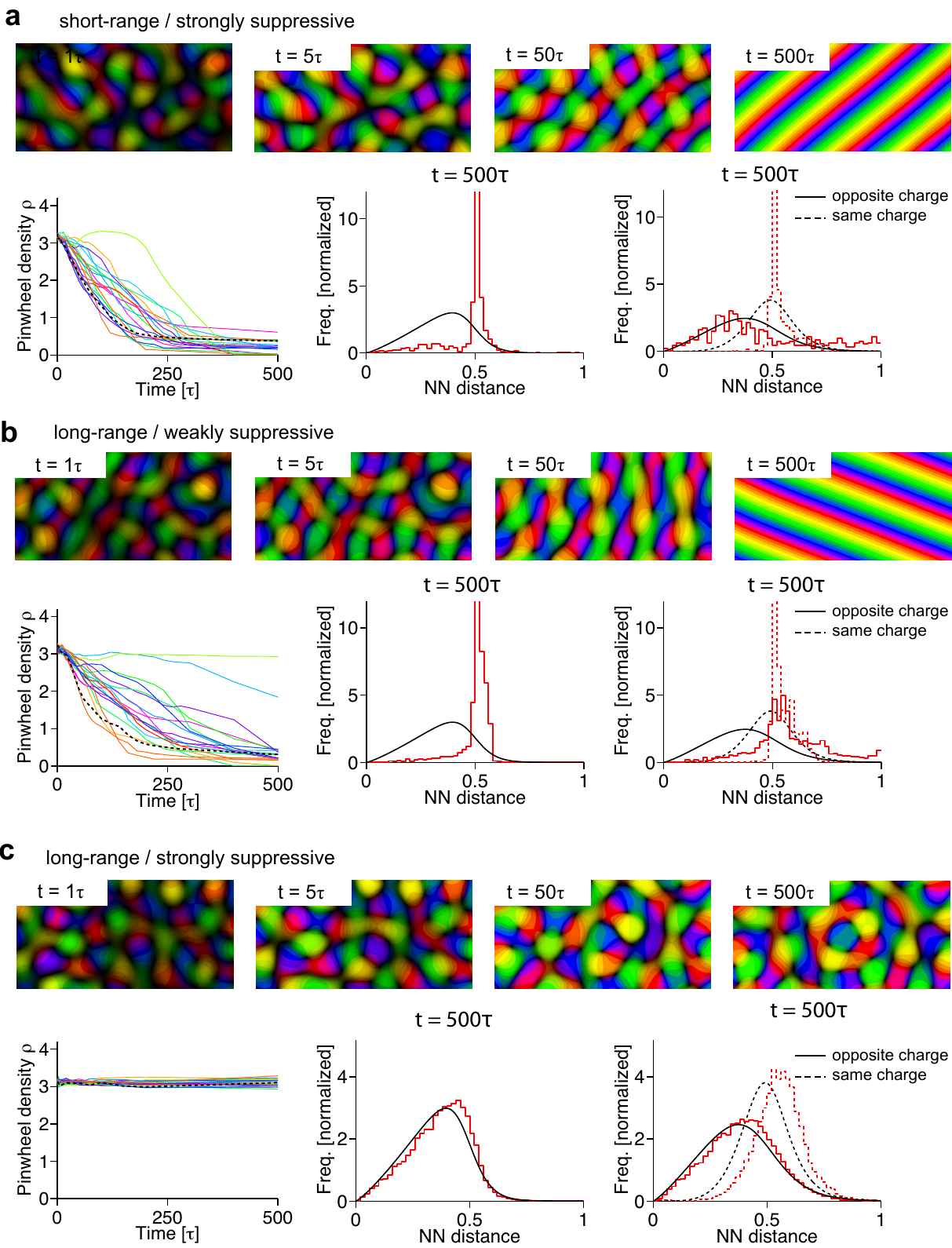}
\caption{Dynamics of the long-range interaction model (\eqref{eq2.7}) with interaction strength decaying as $r^{-4}$ (\fref{phase diagram r to the minus four}). (a) Upper row: Snapshots of a numerically obtained solution of the model for short-range strongly suppressive interactions ($g_{sr}=-0.27$, $g_{lr}=-2.04$, $\gamma/\Lambda=0.25$) with weakly orientation-selective random initial condition. Lower row, left: Pinwheel density time courses for $N=20$ simulations (left, gray traces, individual simulations; black trace, simulation in upper row; parameters as in upper row). Middle and right: Statistics of nearest neighbor pinwheel distances at $t=500\tau$, averaged over $N=20$ simulations for pinwheels pairs of arbitrary (middle), opposite and equal sign (right) and parameters as in upper row. (b) As a, but for long-range weakly suppressive interactions ($g_{sr}=-0.1$, $g_{lr}=-1.2$, $\gamma/\Lambda=2.2$). (c) As a, but for long-range and strongly suppressive interactions ($g_{sr}=0.55$, $g_{lr}=-2.04$, $\gamma/\Lambda=2.2$). All snapshots are insets from simulations with $22\Lambda \times22\Lambda$  aspect ratio on a $128\times128$ mesh. Initial conditions are the same in a, b, and c.}
\label{dynamics powerlawminus four model}
\end{figure*}

\subsection*{Simultaneous development of horizontal connections and OPMs}

\begin{figure*}[t]
\includegraphics[width=\textwidth,height=0.75\textheight,keepaspectratio]{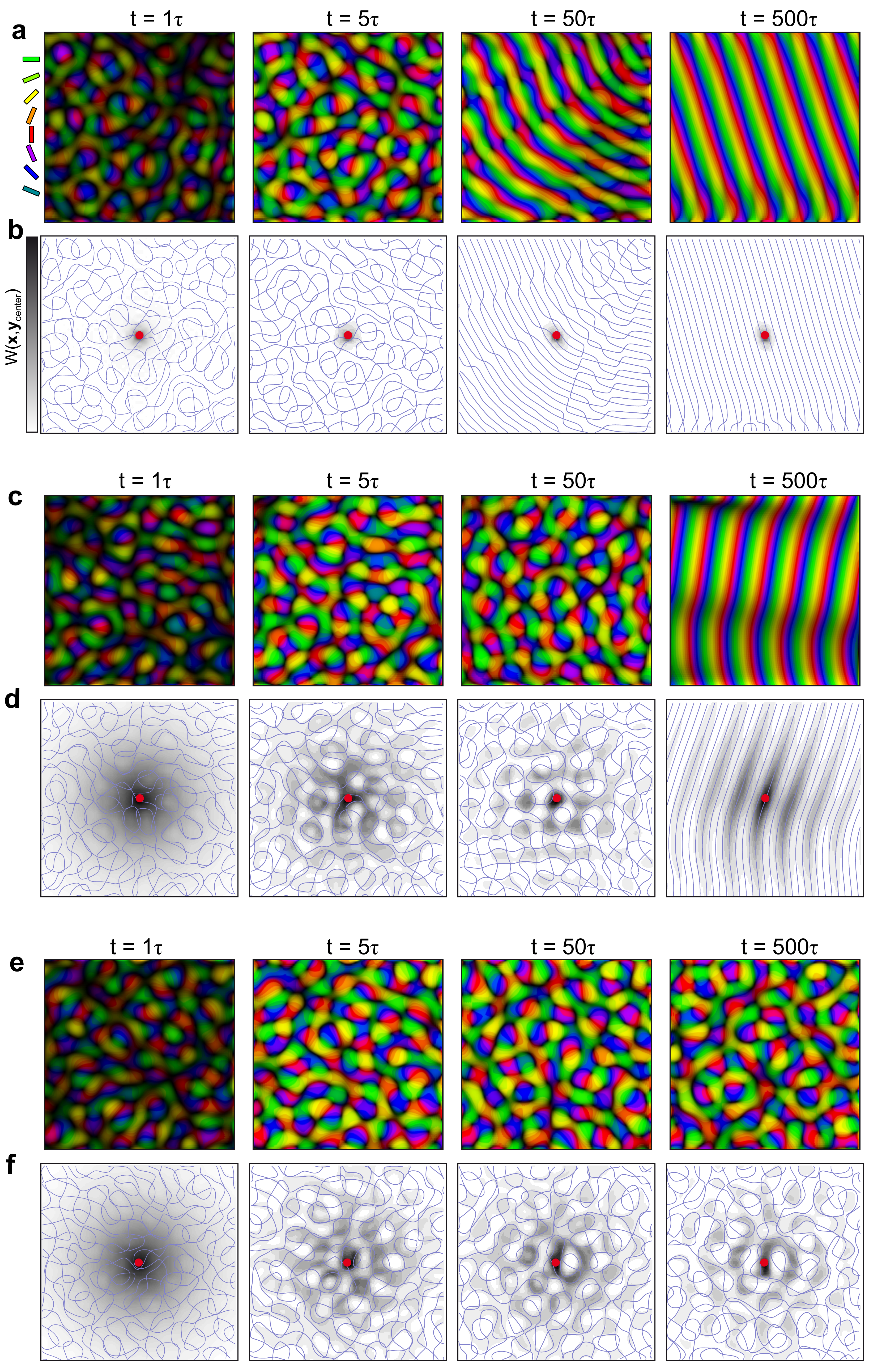}
\caption{Simultaneous development of OPMs and tangential connections in the model. (a, b) Snapshots of OPM development (a) and the corresponding tangential connections $W(\mathbf{x},\mathbf{y}_{center})$ according to \eqref{eq1.6} (b) for short-range strongly suppressive connections decaying as a Gaussian function (parameters as in \fref[a]{Dynamics-Gaussian-Model}). The red dot in b indicates the position of $\mathbf{y}_{center}$. (c, d) As a, b but for long-range weakly suppressive interactions (parameters as in \fref[b]{Dynamics-Gaussian-Model}). (e, f) As a, b but for long-range strongly suppressive interactions (parameters as in \fref[c]{Dynamics-Gaussian-Model}).}
\label{W z development}
\end{figure*}

At the beginning of this chapter, we started out by proposing an optimization model for the joint development of the system of tangential connections and OPMs. However, so far, we have exclusively studied the dynamics of the OPM in the presence and absence of long-range interactions of different types after the dynamics of the connections has been adiabatically eliminated. In the model, long-range suppressive interactions are critical where suppressive means suppressing the development of the same orientation as the projecting neurons. What happens to the tangential connections in this adiabatic limit during orientation preference map development? \fref{W z development} qualitatively illustrates the types of connectivity rearrangements that occur in the three main regimes of the model considered in this chapter. If connections are short-range (\fref[a]{W z development}, \fref[b]{W z development}), rearrangement during the convergence to stripe-like OPM patterns are subtle. The connection profile slightly elongates along the axis of the stripes during the developmental dynamics (\fref[b]{W z development}, most right). In the case of long-range but weakly suppressive interactions (\fref[c]{W z development}, \fref[d]{W z development}), connectivity sparsifies from an initially nearly isotropic system of connections and develops into a Gabor-function-like arrangement, in which stripe-like domains of the same orientation preference are preferentially connected. In fact, for $z(\mathbf{x})\sim e^{i\mathbf{kx}}$, Gaussian kernel $K(|\mathbf{x}|)$, and fixed $\mathbf{y}$, \eqref{eq1.6} describes a Gabor function. For long-range and strongly suppressive interactions, the main change between the initially isotropic connectivity profile and the connections at later stages is obtained through selective pruning of connections (\fref[e]{W z development}, \fref[f]{W z development}). This process very much resembles the refinement of horizontal connections observed in experiment \cite{catz_90}, \cite{Lubke:1992tn}, \cite{Lubke:1992vn}, \cite{Durack:1996p8159}.

\subsection*{General stability ranges for the one-parametric long-range interaction models}

In the following two sections, we generalize the results obtained in \cite{wolf_diss_98} and compute the extrinsic, intrinsic, and asymptotic stability ranges of $n$-ECPs in order parameter models with long-range interactions of arbitrary spatial dependence. 

\subsubsection*{Intrinsic and extrinsic stability boundaries}

\begin{figure*}[t]
\includegraphics[width=\textwidth,height=0.75\textheight,keepaspectratio]{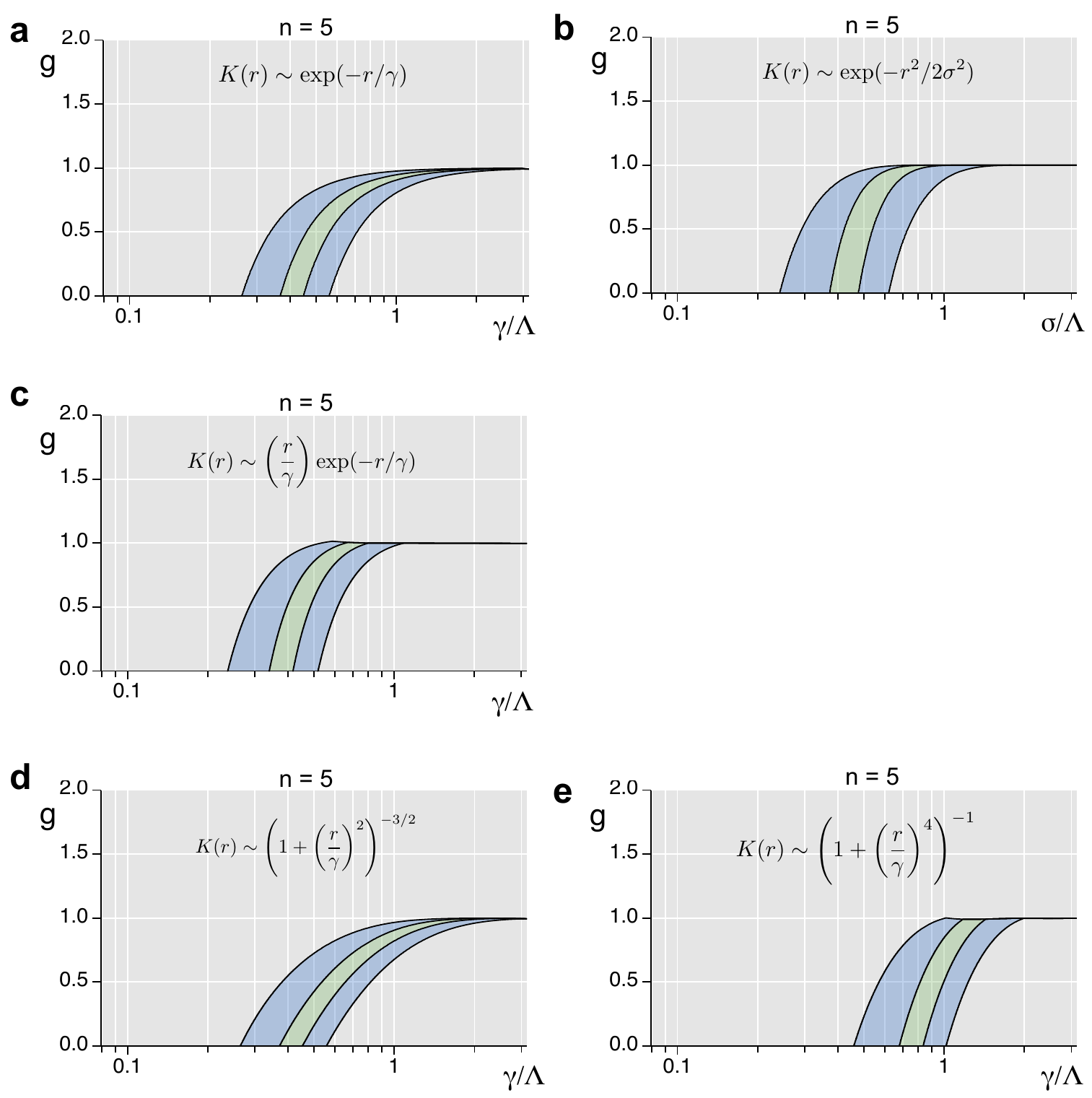}
\caption{Extrinsic and intrinsic stability ranges in the one-parametric model limits with different types of biologically plausible long-range interactions. Depicted are the stability ranges for a planform with five active modes for (a) exponentially decaying interactions, (b) Gaussian interactions, (c) locally non-orientation-selective interactions $K(r)\sim r\,e^{-r/\gamma}$, (d) interactions, decaying as $r^{-3}$, and (e) interactions, decaying as $r^{-4}$. The left/right border of the blue region is given by the condition for intrinsic/extrinsic stability. In the green region, the ECP with 5 active modes possesses minimal energy among all other ECPs.}
\label{extrinsic and intrinsic stab ranges}
\end{figure*}

In all of the models considered so far, the angle-dependent interaction function $g(\alpha)$ is $\pi$ -periodic (\eqref{eq2.11}) and, hence, the stability properties of $n$-ECPs do not depend on the specific configuration of active modes \cite{Wolf:2005p190}, \cite{Wolf:2005ug}. Following \cite{wolf_diss_98}, \cite{Wolf:2005ug}, we refer to the stability of an $n$-ECP within its system of modes as intrinsic stability. The stability against other Fourier modes on the critical circle is referred to as extrinsic stability. To analyze the intrinsic stability of an ECP with $n$ active modes $A_{i}$ and $n$ inactive modes $B_{i}$, we linearize 

\begin{equation}
    \dot{A}_{i}=rA_{i}-A_{i}\sum_{j=1}^{N}g_{ij}|A_{j}|^{2}-\bar{A}_{i^{-}}\sum_{j=1}^{N}f_{ij}A_{j}A_{j^{-}}\,,
\label{general amplitude equations 1}
\end{equation}

[eq:general-amplitude-equations-1] around the fixed point $|A_{i}|=|A_{0}|=(\sum_{j}g_{0j})^{-1/2}$ and $B_{i}=B_{0}=0$ for small deviations $a_{i}$ and $b_{i}$. This results in the linear dynamics

\begin{align}
    \partial_{t}a_{i}	&=	-\frac{2}{\sum_{j}g_{0j}}\sum_{j}g_{ij}a_{j}\\
\partial_{t}b_{i}	&=	\frac{1}{\sum_{k}g_{0k}}\left(1-\sum_{k}(1+\delta_{ik})g_{ik}\right)b_{i}-2\sum_{j}f_{ij}A_{j}\bar{A}_{i}b_{j}\,.
\end{align}

The stability of the amplitudes $A_{i}$ is ensured by requiring that the matrix $g_{ij}$ has only positive eigenvalues. The stability of the $B_{i}$s requires that the matrix 

\begin{equation}
    \begin{split}
        F_{ij}	&=	\frac{1}{\sum_{k}g_{0k}}\left(1-\sum_{k}(1+\delta_{ik})g_{ik}\right)-2f_{ij}A_{j}\bar{A}_{i}\\
	&=	-\frac{g_{ii}}{\sum_{k}g_{0k}}-2f_{ij}A_{j}\bar{A}_{i}
    \end{split}
\end{equation}

has only negative eigenvalues. According to \cite{wolf_diss_98}, the condition $g<1$ together with the minimal eigenvalue $\omega_{min}^{n}$ of $g_{ij}$ being larger than zero, are, thus, necessary and sufficient for the intrinsic stability of an $n$-ECPs provided that the interaction large is sufficiently large. 

An $n$-ECPs is extrinsically stable if \cite{wolf_diss_98}, \cite{Wolf:2005ug}

\begin{equation}
    g(0)/2-g(\alpha-\alpha_{0})+\sum_{j=1}^{n-1}(g(\alpha_{j})-g(\alpha_{j}-\alpha))<0\,,
\end{equation}

with $\alpha_{j}=j\pi/n$ for all angles $0<\alpha<2\pi$. The above condition is equivalent to

\begin{equation}
    g(0)/2-g\left(\frac{\pi}{2n}\right)+\sum_{j=1}^{n-1}\left(g\left(\frac{j\pi}{2n}\right)-g\left(\frac{\pi}{2n}(1-2j)\right)\right)<0\,.
\end{equation}

In summary, for any given number of active modes n the conditions for extrinsic and intrinsic stability define two stability borders $g_{n}^{*i}(\gamma k_{c})$ and $g_{n}^{*e}(\gamma k_{c})$ of an $n$-ECP

\begin{equation}
    0=\left.\omega_{min}^{n}\right|_{\gamma,g=g_{n}^{*i}(\gamma k_{0})}
    \label{intrinsic stab border}
\end{equation}

\begin{equation}
    0=\left.g(0)/2-g\left(\frac{\pi}{2n}\right)+\sum_{j=1}^{n-1}\left(g\left(\frac{j\pi}{2n}\right)-g\left(\frac{\pi}{2n}(1-2j)\right)\right)\right|_{\gamma,g=g_{n}^{*e}(\gamma k_{0})}\,.
    \label{extrinsic stab border}
\end{equation}

The resulting extrinsic and intrinsic stability ranges for the one-parametric limit of all model instances considered in this chapter are depicted in \fref{extrinsic and intrinsic stab ranges} in the case of an ECP with five active modes.

\subsubsection*{Asymptotic stability boundaries}

\begin{figure*}[t]
\includegraphics[width=\textwidth,height=0.75\textheight,keepaspectratio]{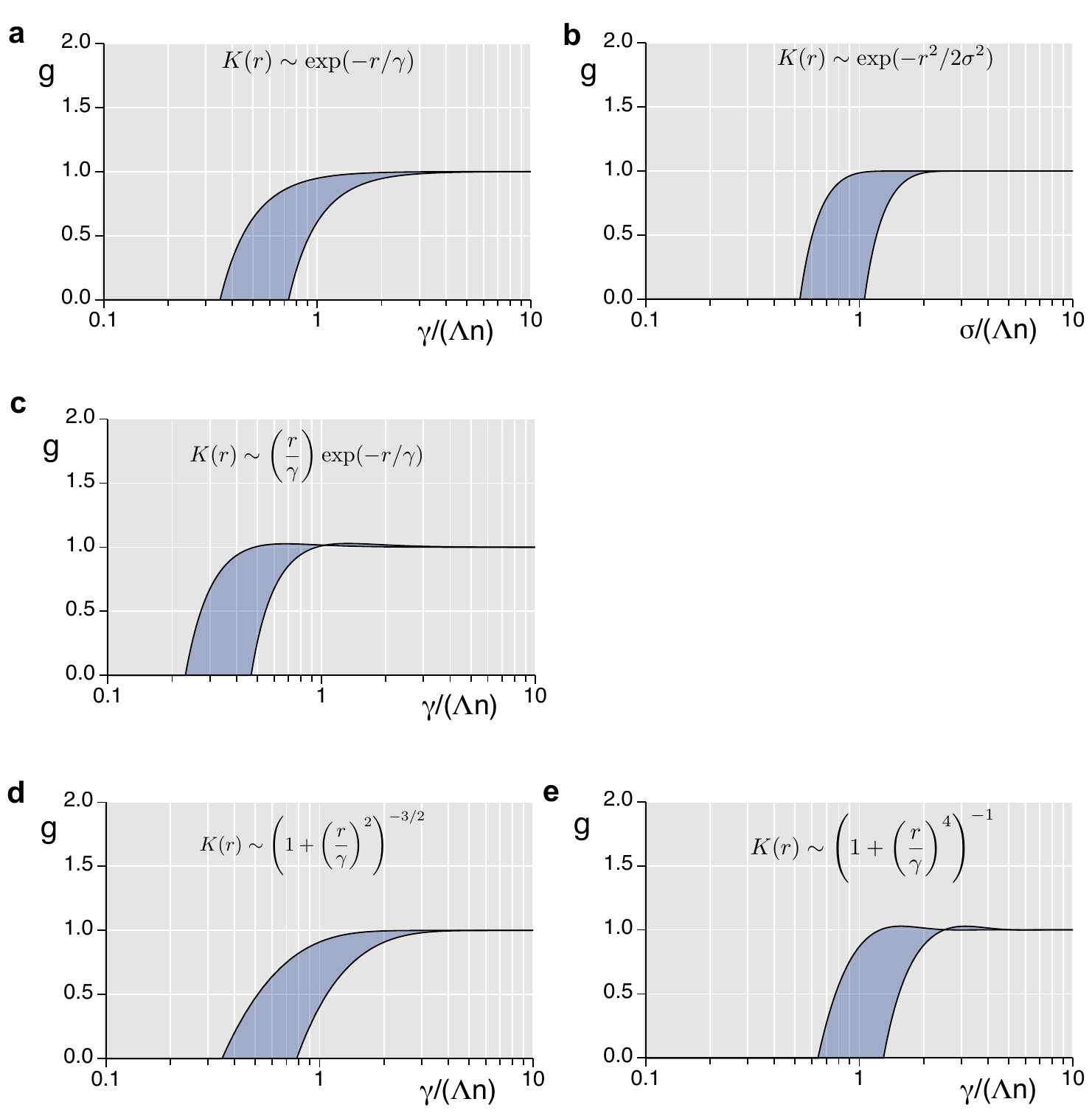}
\caption{Asymptotic stability ranges of $n$-ECPs in long-range interaction models with (a) exponentially decaying interactions (b) Gaussian interactions (c) locally non-orientation-selective interactions $K(r)\sim r\,e^{-r/\gamma}$ (d) interactions decaying as $r^{-3}$ (e) interactions decaying as $r^{-4}$.}
\label{asymptotic stab ranges}
\end{figure*}

In this section, we show that the stability boundaries asymptotically scale as 

\begin{equation}
    g_{n}^{*i/e}(\gamma k_{0})=g^{*i/e}\left(\frac{\gamma k_{0}}{n}\right)
\end{equation}

and derive approximate expressions for the asymptotic stability boundaries $g^{*i/e}$ of an $n$-ECP in the limit of large $n$, and large interaction width $\gamma/\Lambda$ . The derivation closely follows \cite{wolf_diss_98}. 

We start by restating the angle-dependent interaction functions: 

\begin{widetext}
\begin{align}
    g(\alpha)	&=	g+(2-g)\left(F_{0}(k_{c}\sqrt{(2(1+\cos\alpha))})+F_{0}(k_{c}\sqrt{(2(1-\cos\alpha))})\right)\\
f(\alpha)	&=	g(\alpha)/2\,,
\end{align}
\end{widetext}

with $F_{0}$ denoting the Hankel transform of the interaction kernel
For large interaction width $\gamma$ , \eqref{extrinsic stab border} is approximately given by

\begin{equation}
    g(0)/2+g(\pi/n)+2g(\pi/(2n))=0
    \label{extrinsic stab border simplified}
\end{equation}

since in this case

\begin{equation}
    \sum_{j=2}^{n-1}\left(g\left(\frac{j\pi}{2n}\right)-g\left(\frac{\pi}{2n}(1-2j)\right)\right)\simeq\sum_{j=1}^{n-1}(g-g)=0\,.
\end{equation}

Furthermore, for $n$ large, $g(\alpha)$ is evaluated in \eqref{extrinsic stab border simplified} only for very small angles, meaning

\begin{equation}
    g(\alpha)\simeq g+(2-g)\left(F_{0}(k_{c}\sqrt{2})+F_{0}(k_{c}\alpha)\right)
\end{equation}

and again, for $(k_{c}\gamma)$ large, 

\begin{equation}
    g(\alpha)\simeq g+(2-g)F_{0}(k_{c}\alpha)\,.
\end{equation}

 Thus, the condition for extrinsic stability reduces to 

 \begin{equation}
     1-g+(2-g)\left(F_{0}\left(k_{c}\frac{\pi}{n}\right)-2F_{0}\left(k_{c}\frac{\pi}{2n}\right)\right)=0\,.
 \end{equation}

For rapidly decaying $F_{0}$, one ensures 

\begin{equation}
    F_{0}\left(k_{c}\frac{\pi}{n}\right)-2F_{0}\left(k_{c}\frac{\pi}{2n}\right)>-1
\end{equation}

and finds the condition for extrinsic stability by solving for $g$:

\begin{equation}
    g_{n}^{*e}(\gamma k_{c})=1+\frac{F_{0}\left(k_{c}\frac{\pi}{n}\right)-2F_{0}\left(k_{c}\frac{\pi}{2n}\right)}{1+F_{0}\left(k_{c}\frac{\pi}{n}\right)-2F_{0}\left(k_{c}\frac{\pi}{2n}\right)}\,.
\end{equation}

This function only depends on $k_{c}\gamma/n$ and, thus, confirms the above hypothesized scaling. The border of intrinsic stability is given by the minimal eigenvalue of the cyclic matrix $g_{ij}$, which in the limit $k_{c}\gamma$  being large can be approximated by
\begin{widetext}
\begin{equation}
    \begin{split}
        g_{0j}	&=	-\delta_{0j}+g+(2-g)\left(F_{0}\left(k_{c}\sqrt{2\left(1-\cos\left(\frac{\pi}{n}j\right)\right)}\right)+F_{0}\left(k_{c}\sqrt{2\left(1+\cos\left(\frac{\pi}{n}j\right)\right)}\right)\right)\\
	&\simeq	-\delta_{0j}+g+(2-g)\left(F_{0}\left(k_{c}\frac{\pi j}{n}\right)+F_{0}\left(k_{c}\frac{\pi}{n}(n-j)\right)\right).
    \end{split}
\end{equation}
\end{widetext}
For the eigenvalues of $g_{ij}$ one obtains
\begin{widetext}
\begin{equation}
    \begin{split}
        \omega_{l}^{n}	&=	\sum_{j=0}^{n-1}\cos\left(\frac{2\pi}{n}jl\right)g_{0j}\\
	&=	-1+n\,g\,\delta_{l0}+(2-g)\underbrace{\sum_{j=0}^{n-1}\cos\left(\frac{2\pi}{n}jl\right)\left(F_{0}\left(k_{c}\frac{\pi j}{n}\right)+F_{0}\left(k_{c}\frac{\pi}{n}(n-j)\right)\right)}_{\Omega_{l}^{n}}\,.
    \end{split}
\end{equation}
\end{widetext}

The task now is to find the minimal eigenvalue $\omega_{min}^{n}$, i.e. to minimize the function 

\begin{equation}
    \begin{split}
        \Omega_{l}^{n}&=\sum_{j=0}^{n-1}\cos\left(\frac{2\pi}{n}jl\right)\left(F_{0}\left(k_{c}\frac{\pi j}{n}\right)+F_{0}\left(k_{c}\frac{\pi}{n}(n-j)\right)\right)\\
        &\simeq\sum_{j=-\infty}^{\infty}\cos\left(\frac{2\pi}{n}jl\right)F_{0}\left(k_{c}\frac{\pi j}{n}\right)
    \end{split}
\end{equation}

with respect to $l$. Solving 

\begin{equation}
    \frac{\partial\Omega_{l}^{n}}{\partial l}\simeq\sum_{j=-\infty}^{\infty}\sin\left(\frac{2\pi}{n}jl\right)\frac{2\pi}{n}j\:F_{0}\left(k_{c}\frac{\pi j}{n}\right)=0\,,
\end{equation}

yields the two solutions $l=0$ and $l=n/2$ for $l\in[0,n-1]$. Since

\begin{equation}
    \frac{\partial^{2}\Omega_{l}^{n}}{\partial l^{2}}\simeq-\sum_{j=-\infty}^{\infty}\cos\left(\frac{2\pi}{n}jl\right)\left(\frac{2\pi}{n}j\right)^{2}\:F_{0}\left(k_{c}\frac{\pi j}{n}\right)\,,
\end{equation}

these two solutions can be expressed as

\begin{equation}
    \left.\frac{\partial^{2}\Omega_{l}^{n}}{\partial l^{2}}\right|_{l=0}=-\sum_{j=0}^{\infty}\left(\frac{2\pi}{n}j\right)^{2}\:F_{0}\left(k_{c}\frac{\pi j}{n}\right)<0
\end{equation}

and

\begin{equation}
    \left.\frac{\partial^{2}\Omega_{l}^{n}}{\partial l^{2}}\right|_{l=n/2}=-\sum_{j=\infty}^{\infty}(-1)^{j}\left(\frac{2\pi}{n}j\right)^{2}\:F_{0}\left(k_{c}\frac{\pi}{n}j\right)\,,
\end{equation}

always assuming that $F_{0}(k)$ decays faster than $k^{-3}$ for $k\rightarrow\infty$. In this case, it is not difficult to show that $\Omega_{l}^{n}$ has indeed a minimum at $l=n/2$. Thus, the minimal eigenvalue of $g_{ij}$ can be approximately given by

\begin{equation}
    \omega_{min}^{n}\simeq\Omega_{n/2}^{n}=-1+(2-g)\sum_{j=-\infty}^{\infty}(-1)^{j}F_{0}\left(k_{c}\frac{\pi j}{n}\right)
\end{equation}

and again scales with $k_{c}\gamma/n$ as assumed above. The resulting asymptotic stability ranges for all model instances considered in this chapter are depicted in \fref{asymptotic stab ranges}. They demonstrate that also the asymptotic stability ranges for the various types of biologically plausible interactions are almost independent of the precise spatial dependency of the long-range interactions.

\section*{Discussion}

In this study, we  examined a comprehensive set of optimization models for the joint development of the system of long-range tangential connections and the pattern of orientation preferences. Addressing whether the parallel development of the system of tangential connections and the OPM can be viewed as a dynamical optimization process and whether and how different types of long-range interactions like those mediated in the visual cortex by the system of tangential connections or mediated by visual inputs with long-range correlations are able to stabilize orientation preference patterns with realistic pinwheel-rich layouts. We introduce a variational model for the coupled dynamics of connections and OPM. We adiabatically eliminated the time-dependent system of tangential connections to obtain an effective integro-differential equation for the development of the OPM that includes non-local interactions. Series expansion of this equation in the vicinity of the bifurcation point together with weakly nonlinear analysis led to amplitude equations with which pattern selection in these models could be analyzed. We calculated the complete phase diagram of stable solutions near the pattern formation threshold for models with Gaussian, exponential, power-law interactions as well as for models in which local connections are non-orientation-selective. We found that the spatial organization of stationary maps is entirely insensitive to the structure of long-range coupling; all types of long-range interactions are capable of stabilizing realistic patterns of orientation columns, provided the relative strength of long-range interactions compared to local interactions exceeds a critical strength; pinwheel stabilization by long-range intracortical interactions is highly robust and thus the spatial layout of orientation columns is expected to be fairly insensitive to the nature of long-range interactions.

The robustness of pinwheel stabilization can explain why in experiments orientation maps appear to be almost unaltered by dark-rearing or abnormal visual experience. Only genetic or experimental perturbations that are able to confine the lateral interactions in the visual cortex to a range smaller than a hypercolumn are predicted to induce a breakdown of spatially complex orientation maps into pinwheel sparse or crystal-like patterns \cite{Kaschube:2010p6548}. According to the model, neither dark-rearing nor any other experimental manipulation has so far been able to drive visual cortical development into such a regime.

\section*{Acknowledgments}

We thank Zoe Rowe Stawyskyj, Licheng Zou, Nensi Vengjeli, Matthias Kaschube, Gasper Tkacik and Matthias Häring for fruitful discussions.

This work was supported by the Deutsche Forschungsgemeinschaft (DFG, German Research Foundation) 436260547 in relation to NeuroNex (National Science Foundation 2015276) and under Germany's Excellence Strategy -- EXC 2067/1 -- 390729940, by the DFG -- SFB 1690/1 -- B03, SFB 1286 -- C02 and DFG -- Project-ID 430156276 -- SPP 2205. This work was further supported by a Research Grant from HFSP (Ref.-No: RGP025/2023), and by the Niedersächsisches Vorab of the VolkswagenStiftung through ZN3420 and through the Göttingen Campus Institute for Dynamics of Biological Networks (ZN3326 \& ZN3371). FW acknowledges further support by the Center for Biostructural Imaging of Neurodegeneration, Göttingen, Germany. W.K. was funded by the CNRS ATIP/Avenir program, the Conseil Régional d’Île de France (DIM ELICIT-AAP-2020, 20002719) and grant ANR-25-CE13-6511 by the Agence Nationale de la Recherche (ANR), France. W.K. acknowledges additional support by the CNRS, Institut Curie, and the ANR-PSL-LABEX CELTISPHYBIO.

%\nocite{*}

\bibliography{apssamp}% Produces the bibliography via BibTeX.

\end{document}